\documentclass[jap,reprint,longbibliography,twocolumn,floatfix]{revtex4-2}

\usepackage{adjustbox}
\usepackage{amsmath}
\usepackage{amssymb}
\usepackage{cancel}
\usepackage{dcolumn}
\usepackage{float}
\usepackage{graphicx}
\usepackage{setspace}
\usepackage{textcomp}
\usepackage{units}
\usepackage{xcolor}

\newcolumntype{d}[1]{D{.}{.}{#1}}
\usepackage[driverfallback=dvipdfm]{hyperref}
\hypersetup{
    colorlinks=true,
    linkcolor=blue,
    filecolor=magenta,
    urlcolor=black,
    citecolor=red,
    }

\begin{document}
\title{Electrified Flow on an Externally Wetted Needle \\ in Miniature Liquid Metal Ion Sources}
\author{Sandra M. Troian}
\email[]{Contact author: stroian@caltech.edu; www.troian.caltech.edu}
\author{Cheolmin Im}
\affiliation{California Institute of Technology\\
T. J. Watson Sr. Laboratories of Applied Physics, MC 128-95\\ Pasadena, California 91125}
\date{December 28, 2026}

\begin{abstract}
Miniature liquid metal ion sources for space micropropulsion applications consist of small modular platforms with tens to hundreds of periodically arranged microemitter needles externally wetted by metal propellant drawn from a common reservoir. The sharp wetted tips, each centered near apertures in a grounded extractor electrode, incur field strengths of the order of GV/m. In less than a few microseconds, the apex of a small protrusion accelerating toward the extractor aperture attains the field evaporation point to undergo emission. Details of the flow preceding emission remain scarce due to significant challenges with flow visualization. To help address this problem, we have conducted a numerical study modeled on realistic systems to examine the influence of initial liquid thickness, needle tip curvature radius and applied potential on the electrohydrodynamic flow. High resolution tracking of the liquid/vacuum interface near the tip region reveals five possible configurations: single on-axis or off-axis coronal protrusion, amplitude-modulated instability in the thin and thick regime and electrified drainage. All protrusions remain confined to a small characteristic radius given by a simple sum, whose boundary lies downstream of an interface stagnation ring. Tracking of the interface speed, Maxwell pressure and capillary pressure at the needle tip confirms two stage evolution: relatively constant acceleration at early and intermediate times followed by explosive amplification resembling finite time blowup in flat layer systems. A composite map of all results makes plain the link between liquid pattern and initial Reynolds and Weber numbers.
\end{abstract}

\maketitle

\section{Introduction}
\label{sec:intro}
\vspace{-1em}
The core component of most commercial focused ion beam systems (FIBs) is a liquid metal ion source (LMIS) consisting of a sharp electrified tungsten needle externally wetted by a layer of molten gallium. When the liquid at the needle tip reaches the field evaporation strength of several GV/m, the system emits a slender beam of positive ions. Operation of this process under ultrahigh vacuum conditions coupled with electrostratic lensing for collimation and enhanced ion acceleration has led to remarkable instruments capable of ultra stable emission, very high brightness, high current density and long lifetimes. These impressive features are directly responsible for the subsequent revolution in semiconductor fabrication. FIBs offers nanoscale precision in site-specific implantation and doping, repair of isolated grain boundary defects, profile specific ablation, lamella preparation for transmission electron microscopy and serial sectioning for 3D tomography \cite{HH23}. Such nanomachining allows control over the shape, size and composition of atomic clusters and has therefore become  central to the development of next stage quantum materials.

Early in the development of LMIS, researchers also began experimenting with various designs and metals in efforts to construct small thrusters for space applications \cite{K61}. Trial and error testing led to early success with macroemitter needles mounted in the center of a cylindrical reservoir of solid indium bonded to a heater for melting the propellant on demand. These devices came to be called indium field emission electric propulsion (In-FEEP) thrusters, although that label was misleading since field emission describes release of electrons from a negatively charged source, not ion emission from a positively charged liquid metal. By the early nineties, work at the Moscow Aviation Institute and Institute of Physics of the National Academy of Sciences of Ukraine led to microgravity testing of In-FEEP systems on the MIR space station \cite{M91} for use in spacecraft potential control and small mass spectrometry systems for planetary sample analysis.  In the three decades that followed, while work at the NASA Lewis Research Center and Jet Propulsion Laboratory focused mostly on electric propulsion with inert gases, research abroad continued advancing LMIS systems for use in space with efforts concentrated at the Seibersdorf Austrian Research Center in Vienna, Technical University in Dresden, Germany, aeronautics centers at the universities of Pisa and Padua in Italy, and the Hitachi Central Research Laboratory in Japan.

The advent of sophisticated microfabrication and lithographic techniques for patterning of silicon and glass substrates is now paying the way for next generation micropropulsion platforms called miniature liquid metal ion sources (\textsf{mLMIS}), containing periodic arrays of microemitter needles. There is now significant investment in this field specifically targeting advancement of small, attachable and easily integrated modules for purposes of  precision pointing and station-keeping in drag-free control of small CubeSats, small spacecraft formation flying and surveillance and monitoring \cite{T03}. Such uses place even more stringent demands on design and operation to ensure high accuracy, high reproducibility and fail-safe operation for missions extending several years.

Finer control over the electrohydrodynamic flow of a liquid metal coating a microemitter needle as the fluid advances toward the field evaporation point requires more knowledge than currently available in the literature. Details of the liquid distortion process, rate of acceleration and protrusion profiles as they evolve near the needle tip remain scarce due to complexities of the visualization technique described in Section \ref{sec:imaging}. So far, most of the knowledge in this field stems either from images of the liquid metal as it actively undergoes emission or measurements of spray mode profiles and ion current values extracted from systems utilizing ionic liquids \cite{PM91,OS03,MT20}. However, these two categories of propellant behave rather differently since liquid metals in vacuo represent perfectly conducting fluids while ionic liquids are leaky dielectric fluids \cite{MT69,M81,S97}. Notably, simulations have demonstrated that ionic liquids undergo tip streaming by which a very slender fluid thread emanating from the apex of an elongating protrusion disintegrates by a Rayleigh-like instability into a cloud of charged droplets called an electrospray \cite{CB08,BT11,CB13,GS14}. By contrast, perfectly conducting liquids emit a slender cloud of singly or multiple charged ions directly from the apex of the sharpening protrusion without an intermediary formation \cite{SL00,Z01,S04,SZ04,BT11,HC18,AT19,ZT21,Z24}.

Early theoretical studies of protrusion formation in a perfectly conducting fluid \cite{T35,F36} relied on Bernoulli analysis of the free surface in the inviscid limit. These studies demonstrated that above an electric field strength sufficiently large to overcome fluid leveling by capillary and/or gravitational forces, the interface sprouts a small cuspidal protrusion shaped by the opposing influence of Maxwell (i.e. electric) and capillary stresses. Once formed, the protrusion undergoes acceleration with continuous apical sharpening caused by self-reinforcement of the local electric field strength. This process races toward the field evaporation point - estimated to be of the order of $10~\textrm{GV/m}$ - at which point ions are released.

Since then, advances in numerical techniques have facilitated in-depth analysis of electrohydrodynamic (EHD) flow either in an isolated charged droplet embedded in vacuum or other liquid or a finite or semi-infinite flat liquid volume in contact with vacuum and exposed to a uniform normal oriented field \cite{SL00,SZ04,S04,CB08,BT11,CB13,AT19,ZT21}.  The algorithms for these studies include marker-and-cell technique with adaptive numerical grid generation and forward Euler time integration, finite element method with elliptic mesh generation and adaptive, implicit time integration, boundary integral methods, and the arbitrary Lagrangian-Eulerian (ALE) finite element method with adaptive, implicit time stepping described further in Section \ref{subsec:alg}. To our knowledge however, there are no numerical studies in the literature which have quantified the influence of high tip curvature, initial film thickness and applied potential on EHD flow neither in macroscale nor microscale LMIS systems.
\vspace{-0.05in}

\section{Externally wetted \textsf{LMIS} needles}
\label{sec:extwetneedles}
\subsection{Macroemitter needles}
\label{sec:macroneedles}
\vspace{-1em}
The original design of macroemitter needles used in LMIS systems consisted simply of a small droplet of molten metal protruding from the tip of a fine metal capillary held in close proximity to an apertured counter electrode. Even in capillaries with very small bore radii, the sessile droplet was still prone to vibration, oscillation and unstable emission especially under conditions of low emission current \cite{MT86}. This problem was mitigated by  introduction of externally wetted solid needles fabricated from a slender wire of tungsten, a metal of high strength and high melting point able to withstand extremely high field strengths. The needle tip was sharpened by an electrochemical process which produced a shape resembling a  circular paraboloid \cite{WH79,M80,PM91} with tip curvature radii in the range of 0.1 to 10 microns \cite{CJ75,CJ78,PM91}. Longitudiinal grooves were sometimes also etched into the surface of the needle shank to ensure sufficient supply of liquid metal to the tip. This practice, however, sometimes caused unstable operation from liquid oversupply to the tip, similar to the original problem with a sessile drop on a capillary tip. The layer of solid metal to serve as the source of ions was then  deposited onto the needle surface either by conventional dip coating or spontaneous wicking and spreading from a molten pellet positioned at the needle base. The metal layer was solidified in place and heated on demand when needed. The macroemitter needle and other components were then placed under high vacuum to prevent formation of any surface oxide or contaminant layers which might impede flow to the needle tip. Gallium has remained the metal of choice in commercial FIB systems due to its low melting point, low vapor pressure and low reactivity. Various eutectic and multicomponent alloys are also being investigated for fabrication of magnetic nanostructures and quantum materials requiring other refractory metals \cite{BG16}.
\begin{figure}[!htbp]
\includegraphics{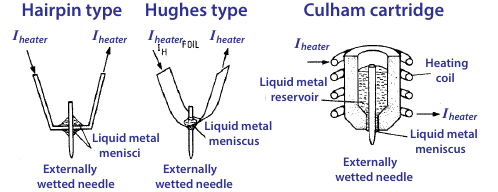}
\caption{Three basic types of LMIS macroemitters based on an externally wetted needle. Adapted from Fig.~1 of Ref. \onlinecite{PK85}.}
\label{fig:extwetneedle}
\end{figure}

Illustrated in Fig. \ref{fig:extwetneedle} are the three most popular LMIS designs built around an externally wetted macroemitter needle. The hairpin filament found in most commercial FIB systems consists of a metal scaffold spot-welded onto the needle base. Once the scaffold is heated, the pellet of solid metal between the shanks of the hairpin liquefies and the resulting thin film spreads to coat the surface of the needle by capillary flow. This passive method of fluid transport is self-regulating, allowing spontaneous replenishment of propellant depleted by ion emission. The Hughes system behaves similarly except that the heating element is a thin ribbon of curved metal with a circular perforation to accommodate the needle and metal pellet. The Culham cartridge differs from both in that the needle is inserted within a cylindrical ampoule filled with liquid metal. Its height is adjusted to allow the wetted tip to protrude slightly from the ampoule. The needle is easily retracted into the ampoule and repositioned whenever replenishment is required.

Figure \ref{fig:photos}(a) shows an example of a new class of macroneedle LMIS fabricated of porous tungsten \cite{KR21,MA21,MA22}. These macroemitters are formed by injection molding of submicron tungsten grains shaped into slender needles by electrochemical etching \cite{TG10}. Indium is used as the propellant since it wets the tungsten grains quite well. The porosity of the needle, controlled by the choice of grain size, allows spontaneous wicking and replenishment of the propellant film, especially advantageous for operation in microgravity conditions. The crown-like array in Fig. \ref{fig:photos}(a) was first introduced by a collaboration between the European Space Agency and the Austrian research center FOTEC Forschungs und Technologie Transfer GmbH. Small compact blocks, each containing one crown-like thruster with a dedicated power processing unit and indium propellant, are now commercially available \cite{E26} for maneuvering small satellites weighing 150 kg or less.
\subsection{Microemitter needles}
\label{sec:microneedles}
\begin{figure}[!htbp]
\includegraphics{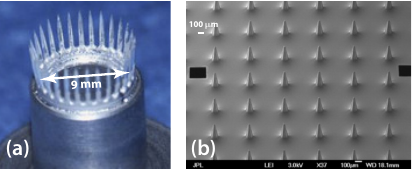}
\caption{Modern LMIS designs based on externally wetted needles. (a) Macroscale LMIS with crown diameter of about 9 mm containing 28 porous tungsten needles. Adapted from Ref. [\onlinecite{TG10}]. (b) Portion of square array of \textsf{mLMIS} with $500~\mu\textrm{m}$ pitch containing 400 silicon needles about $300 \mu$ in length with approximate tip curvature radius of $2 \mu\textrm{m}$. Adapted from Ref [\onlinecite{MG16a, MG16b}].}
\label{fig:photos}
\end{figure}

\vspace{-1em}
The most recent advances in the field are turning to new designs for \textsf{mLMIS} similar to the layout of flat panel pixel systems. Researchers have introduced chip size modular platforms patterned with tens to hundreds of metalized silicon microneedles externally wetted by a layer of liquid metal wicked from a common reservoir. These systems harbor potential for scalable thrust, low mass, high specific impulse and high efficiency operation. The \textsf{mLMIS} chip in Fig. \ref{fig:photos}(b) showing a portion of an array of 400 microemitter needles was fabricated from a single block of silicon by a complex process involving grey scale e-beam lithography, deep reactive ion etching and thermal evaporation of metal propellant \cite{MG16a,MG16b}. Small pyrex heating elements bonded to the chip perimeter were activated on demand to liquefy the metal propellant. The grounded extractor electrode was made from a metallized silicon membrane perforated by a matching array of circular apertures (not shown). These types of microarray platforms as well as newer ones for electrospray systems \cite{CG22} contain microemitter needles measuring a few hundred $\mu\textrm{m}$ in length and tens to a few hundred $\mu\textrm{m}$ in width, with tip curvature radii ranging from a hundred nanometers or less to several $\mu\textrm{m}$. The distance between the emitter tips and extractor electrode range from about $50 \mu\textrm{m}$ to several hundred $\mu\textrm{m}$ with aperture radii of a few hundred $\mu\textrm{m}$ or smaller.
\vspace{-0.1in}
\subsection{HVTEM imaging of macroemitter LMIS during emission}
\label{sec:imaging}
\vspace{-1em}
High resolution imaging of the liquid metal at the tip of a macroemitter prior to ion emission is extremely challenging because of the ultra small length and time scales governing protrusion formation and acceleration. It appears that  only two groups so far have been able to image the region near the needle tip but only during ion emission. The first reports by Benassayag and co-workers \cite{BS84,BJ85,BS87} in the mid 1980's used high vacuum transmission electron microscopy (HVTEM) of liquid metals such as gallium, silver, gold, copper and tin coating a tungsten wire with a tip curvature radius of about 25 $\mu$m. They confirmed that the electrified liquid did not distort into a Taylor cone \cite{T64} but rather a cusp-like protrusion with emission from the apical region. A decade or so later, Niedrig, Driesel and several co-workers \cite{N96,DM95,DP95,DD96,DM96a,DM96b} used HVTEM to capture videos of pure and alloyed liquid metals in motion. The sequences Driesel presented at a conference in 1995 \cite{D95} show rather complex behavior including a jet-like glow near the cusp apex, microdroplet formation and collapse along the needle shank, protrusions encircled by trailing waves, oscillating parasitic cusps and other phenomena.

Unfortunately, those images and videos suffer significant motion blur caused by the explosive nature of ion emission along with Coulombic influence from space charge. As a result, some of the phenomena reported may stem from optical distortion, oxide formation on the liquid surface from suboptimal temperature or vacuum conditions and other influences. While these remarkable experiments still remain at the forefront of flow visualization in LMIS systems, accurate determination of the shape and acceleration of the liquid/vacuum \textsf{LV} interface still remains out of reach.
\vspace{-0.1in}
\subsection{Focus of current work}
\vspace{-1em}
Clearly, numerical simulations modeled on the geometry and types of liquids used in actual \textsf{mLMIS} are essential in advancing understanding of the EHD flow prior to emission. Simulation based efforts are also key to future design and development of novel architectures for patterned thrust. In this numerical study, we focus on an individual microneedle and examine the influence of three key variables on liquid flow - namely, the initial film thickness, needle tip curvature radius and applied needle potential on the flow leading up to the field evaporation point. The geometry and parameter values are based on realistic \textsf{mLMIS}. The simulations realy on an ALE finite element algorithm previously used to examine late stage blowup behavior in a flat layer of perfectly conducting liquid \cite{AT19}. Updates to the system geometry, meshing and time stepping routines allowed stable high resolution tracking of the rapidly accelerating \textsf{LV} interface near the needle tip up to an electrification strength of 5 GV/m.

This work is organized as follows. Section \ref{sec:theorydetails} describes the system geometry, governing equations, parameter specifications and characteristic scalings for the \textsf{mLMIS} model. Section \ref{subsec:alg} describes important features of the ALE finite element routine which allowed simultaneous capture of both large and small scale features even in regions of the moving boundaries subject to extremely high interface curvature. Section \ref{sec:initE} presents general key features of the initial electric field distribution. There we show that the initial field strength at the liquid coated tip can be approximated to first order by an analytic result for a needle-to-solid plane capacitor derived by Lama and Gallo \cite{LG74}. In Section \ref{sec:ehdpatterns}, we present evolution profiles for the interface shape and flow fields describing five distinct liquid patterns generated from combinations of the three input variables noted above. In Section \ref{sec:tippowerlaw}, results from tracking the interface speed, Maxwell pressure and capillary pressure at the needle tip confirm a two stage evolution process - namely
relatively constant acceleration at early and intermediate times followed by explosive amplification resembling
finite time blowup in flat layer systems. In Section \ref{sec:ReWeMap}, we construct a composite map of all results which reveals the link between liquid pattern and initial Reynolds and Weber numbers. Section \ref{sec:finalremarks} concludes with discussion of the anticipated applicability of the findings to other \textsf{mLMIS} platforms.
\begin{figure}[!htbp]
\includegraphics{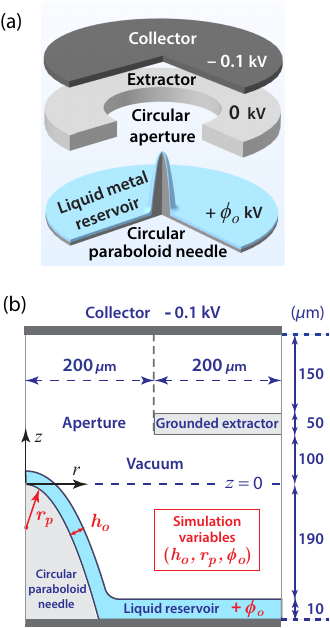}
\caption{Model of axisymmetric \textsf{mLMIS}. (a) Circular paraboloid needle (grey) wetted by initial uniform layer of perfectly conducting liquid (blue) fed from reservoir layer. Needle is centered beneath apertured extractor (pale grey) and collector disk (dark grey). (b) System dimensions are not drawn to scale. Parameter values  $(h_o, r_p, \phi_o)$ listed in Table \ref{tbl:varvals}.}
\label{fig:geom}
\end{figure}
\section{Theoretical Model}
\label{sec:theorydetails}
\vspace{-1em}
In this section we review the essential equations and scalings governing the numerical simulations.
\vspace{-0.1in}
\subsection{Geometry and dimensions of \textsf{mLMIS} model}
\label{subsec:geom}
\vspace{-1em}
Figure \ref{fig:geom} depicts the geometry, dimensions and components of the axisymmetric \textsf{mLMIS} model. An initial uniform layer of perfectly conducting liquid is made to wet the surface of a  needle, both of which are held at a constant and positive potential $+\phi_o$. The microemitter needle is modeled as a solid circular paraboloid, the shape common to many theoretical and experimental studies of externally wetted needles \cite{WH79,M80,BS86,PM91,XR07}. The microemitter is centered below an apertured grounded extractor and a negatively biased collector disk fixed at a small voltage $- 100 \textrm{V}$. The needle is centered in a shallow reservoir of the liquid, whose initial thickness is set to $10~\mu\textrm{m}$. Numerically, the initial liquid layer on the needle shank is merged smoothly with the reservoir liquid by applying a circular fillet of radius $20~\mu\textrm{m}$ in the meniscus region.

The coordinate origin $(r,z)=(0,0)$ is made to coincide with the tip of the bare needle. Points along the \textsf{LV} interface can therefore assume positive or negative values. The input variables for each simulation run represent the set $(h_o, r_p, \rho_o)$, where $h_o$ is the uniform thickness of the initial liquid layer, $r_p$ is the curvature radius at the paraboloid tip and $\phi_o$ is the voltage applied to the liquid layer. All other dimensions in Figure \ref{fig:geom}(b) remain fixed at the values indicated (except for initial test runs described in Table II of Ref. [\onlinecite{TI26}]). All other important information can be found in Table \ref{tbl:varvals}.
\subsection{Offset surface to a circular paraboloid needle}
\vspace{-1em}
In this section, we describe construction of the relation for the shape of the initial liquid layer made to coat the surface of a circular paraboloid needle. Derivations of the general equations from which we obtain the results below can be found in several excellent references \cite{F86,S80,PM02}. Here and elsewhere, we adopt a cylindrical coordinate system whose longitudinal axis coincides with the axis of symmetry of a circular paraboloid.
\begin{table}[!htb]
\footnotesize
\setlength{\tabcolsep}{1pt}
\renewcommand{\arraystretch}{1.2}
\begin{tabular}{l c l}
\hline
\hline \\ [-8 pt]
\,Quantity & Symbol & \,Numerical value
\vspace{0.02 in}\\
\hline \\ [-8 pt]
\,Gallium density & $\rho$ & \,\, $6100$ kg/m$^3$\\[+2 pt]
\,Gallium viscosity & $\mu$ & \,\, $1.94 \times 10^{-3}$ Pa-s \\[+2 pt]
\,Gallium surface tension & $\gamma$ & \,\, $0.718$ N/m \\[+2 pt]
\,Vacuum permittivity & $\varepsilon_o$ & \,\, $8.8542 \! \times \! 10^{-12}$ F/m \\[+2 pt]
\,Extractor aperture radius & - & \,\, $200~\mu\textrm{m}$ \\[+2 pt]
\,Distance from needle tip & - & \,\, $100~\mu\textrm{m}$ \\[+2 pt]
\quad to extractor bottom && \\[+2 pt]
\,Distance from needle tip & - & \,\, $300~\mu\textrm{m}$ \\[+2 pt]
\quad to collector bottom && \\[+2 pt]
\,Thickness of initial liquid layer & $h_o$ & \,\, $0.1 - 5.0 ~\mu\textrm{m}$ \\[+2 pt]
\,Mean curvature radius & $r_p$ & \,\, $0.1 - 5.0 ~\mu\textrm{m}$\\ [+2 pt]
\quad of needle tip && \\ [+2 pt]
\,Mean curvature radius & $r_p\!+\!h_o$ & \,\, $0.2 - 10 ~\mu\textrm{m}$\\ [+2 pt]
\quad of initial liquid apex && \\ [+2 pt]
\,Collector disk bias voltage & - & \,\, $-100$ V \\ [+2 pt]
\,Extractor electrode potential & - & \,\, 0 V \\ [+2 pt]
\,Liquid voltage potential & $\phi_o$ & \,\, $1.5 - 20 ~\textrm{kV}$ \\ [+2 pt]
\,Activation ramp up time for $\phi_o$ & $t_o$ & \,\, $10^{-12} ~\textrm{s}$ \\ [+2 pt]
\,Measured field strength & $E_o$ & \,\, $0.12 - 8.13 ~\textrm{GV/m}$ \\ [+2 pt]
\quad at initial liquid apex $(r,z) = (0, h_o)$ && \\[+2 pt]
\,Field evaporation strength & $E^\ast$ & \,\,$5~\textrm{GV/m}$\\[0.5em]
\hline \\ [-8 pt]
\,Dimensionless numbers & Symbol & \, Numerical range
\vspace{0.02 in}\\
\hline \\ [-8 pt]
\,Simple ratio & $h_o/r_\textrm{p}$ & \,\, $0.02 - 50$ \\ [+2 pt]
\,Thin/thick film ratio $h^2_o/(r_\textrm{p}+h_o)^2$ & $\alpha$ & \,\, $3.84 \! \times \! 10^{-4} - 0.961$ \\ [+2 pt]
\,Reynolds & \textsf{Re} & \,\, $4 - 1250$\\ [+2 pt]
\,Weber & \textsf{We} & \,\, $5 - 24700$\\ [+2 pt]
\,Bond & \textsf{Bo} & \,\,
$< \mathcal{O}(10^{-6})$\\[+2 pt]
\hline
\hline
\end{tabular}
\caption{Numerical values for simulations of gallium at melting point temperature 303$^\circ$K \cite{IG93} from references in Section \ref{sec:microneedles}. Dimensionless numbers \textsf{Re}, \textsf{We} and \textsf{Bo} defined in Table \ref{tbl:scalings}.}
\label{tbl:varvals}
\end{table}
The generating curve $z_p(r)$ for a surface of revolution defining a circular paraboloid is
\begin{equation}
z_p (r) = - \frac{r^2}{2 r_p},
\label{eq:needlesurface}
\end{equation}
where $r_p$ is the curvature radius at $r=0$. The expression for the local mean curvature $\mathcal{K}_p(r)$ is defined as the average of the two local principal curvatures $\kappa_1(r)$ and $\kappa_2(r)$, as given by
\begin{equation}
\mathcal{K}_p(r) = \frac{1}{2}\big[\kappa_1(r) + \kappa_2(r)\big]~,
\label{eq:meancurvbare}
\end{equation}
which can be expressed in terms of derivatives of the  generating curve such that
\begin{align}
\label{eq:kappa1}
\kappa_1(r) &= \frac{z^{\prime \prime}_p} {[1+(z^\prime_p)^2]^{3/2}} = \frac{-~1}{r_p[1+(r/r_p)^2]^{3/2}}\\
\label{eq:kappa2}
\kappa_2(r) &= \frac{z^\prime}{r [1+(z^\prime_p)^2]^{1/2}}= \frac{-~1}{r_p[1+(r/r_p)^2]^{1/2}}~.
\end{align}
\noindent
Primed superscripts everywhere denote differentiation by $r$. For a circular paraboloid, both curvatures are negative quantities. The mean curvature at $r=0$ simplifies to
\begin{equation}
\mathcal{K}_p(r=0) = - \frac{1}{r_p}~,
\label{eq:tipcurvature}
\end{equation}
since $r_p$ is the radius of the osculating sphere at $r=0$. The mean curvature of the generating curve decreases rapidly with increasing distance $r$.

We now seek an expression for the shape of a uniform layer of liquid thickness $h_o$ wetting the exterior surface of the circular paraboloid. Let the coordinates $[R(r),Z(r)]$ be the locus of points specifying the shape of this layer. By definition, this collection of points defines the offset curve for the envelope of displacement vectors $h_o \hat{\bm{n}}$, where $\hat{\bm{n}}$ is an outwardly pointing normal unit vector along $z_p(r)$. The coordinates $[R(r),Z(r)]$ therefore trace the center location of a circle of radius $h_o$ rolled along the surface $z_p(r)$ \cite{F86} where
\begin{align}
R(r)&=r-h_o \frac{z^\prime_p}{\sqrt{1+(z^\prime_p)^2}}=
r+\frac{h_o r}{r_p \sqrt{1+(r/r_p)^2}}\\
Z(r)&=z_p+\frac{h_o}{\sqrt{1+(z^\prime_p)^2}}
=-\frac{r^2}{2r_p}+\frac{h_o}{\sqrt{1+(r/r_p)^2}}~.
\end{align}
Note that unlike the generating curve $z_p(r)$, the offset curve $[R(r),Z(r)]$ does not describe a parabola \cite{S80}. The local mean curvature $\mathcal{K}_o(r)$ of the offset curve can be conveniently expressed in terms of the principal curvatures of the surface of the circular paraboloid. Accordingly,
\begin{align}
\label{eq:offsetmeancurv}
\mathcal{K}_o(r) &= \frac{1}{2} \left[\frac{\kappa_1(r)}{1-h_o\kappa_1(r)}+ \frac{\kappa_2(r)}{1-h_o\kappa_2(r)}\right]\\
\label{eq:meancurvliq}
&= \frac{1}{2}
\left\{\frac{-~1}{r_p\big[1+(r/r_p)^2 \big]^{3/2}+ h_o} ~ + \right.\\
&\quad \quad \quad \left.  \frac{-~1}{r_p \big[1+(r/r_p)^2 \big]^{1/2}+ h_o} \right\} \notag ~.
\end{align}
From here, we see that the mean curvature at the apex $(r,z) = (0, h_o)$ of the initial uniform liquid layer is simply
\begin{equation}
\mathcal{K}_o(r=0, z=h_o)=-~\frac{1}{r_p + h_o }~.
\label{eq:liqtipmeancurv}
\end{equation}
This result confirms that the radius of the osculating sphere at $r=0$ is simply $r_p + h_o$. As discussed further in Section \ref{sec:numericalresults}, the characteristic  length scale $r_c = r_p + h_o$ plays a key role in this study.

\begin{figure}[!htbp]
\includegraphics{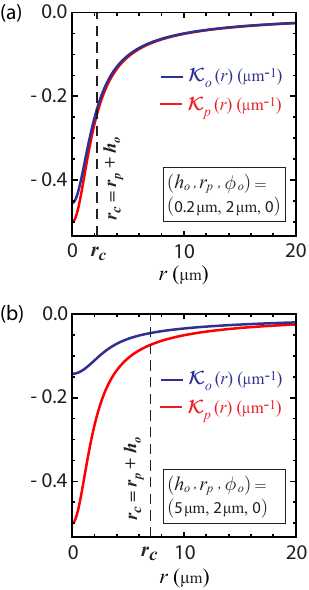}
\caption{Mean curvature functions of the circular paraboloid $\mathcal{K}_p(r)$ [Eqs. (\ref{eq:meancurvbare})-(\ref{eq:kappa2})] and offset surface $\mathcal{K}_o(r)$ [Eq. (\ref{eq:meancurvliq})] for input values $(h_o, r_p)$ (a) $(0.2~\mu\textrm{m}, 2~\mu\textrm{m})$ and (b) $(5~\mu\textrm{m}, 2~\mu\textrm{m})$.}
\label{fig:initmeancurv}
\end{figure}

Shown in Fig. \ref{fig:initmeancurv} are two examples highlight contrasting behavior in the local mean curvature between the surface of a bare and wetted needle. The dashed vertical line denotes the characteristic radius $r_c = r_p + h_o$. Generally, for $h_o/r_c \lesssim 1$, the initial liquid layer conforms rather well to the surface of the circular paraboloid needle except for small deviation near $r=0$. For $h_o/r_c \gtrsim 1$, the deviation between the two curves extends well beyond $r_c$. The magnitude of the initial Maxwell and capillary stresses acting on the \textsf{LV} interface in the region of the needle tip can therefore vary significantly.

\vspace{-0.1in}
\subsection{EHD equations and boundary conditions}
\label{subsec:eqbc}
\vspace{-1em}
In this section we present the governing EHD equations and boundary conditions for the simulations conducted. As indicated in Table \ref{tbl:varvals}, the Bond numbers for the model in this study were estimated to be many orders of magnitude smaller than the Reynolds and Weber numbers. The influence of gravity was therefore negligible and excluded altogether. However as we shall see in Section \ref{subsec:ED}, the gradient in mean curvature of the \textsf{LV} interface yields a downward component to the overall flux which can cause net drainage from too small an applied potential.

Given the large disparity in time scales between the flow  of the viscous liquid and the response time of the electric field in the vacuum layer, the electrostatic approximation holds \cite{S97} such that the voltage potential $\phi(r,z,t)$ satisfies the Laplacian equation
\begin{equation}
\nabla^2 \phi(r,z,t) = 0~.
\label{eq:lap}
\end{equation}
The evolution of the electric field $\vec{E}=-\nabla \phi(r,z,t)$ within the vacuum domain therefore derives exclusively from the motion of the \textsf{LV} boundary. Here and elsewhere, the function $z=\Gamma_\textsf{LV}(r,t)$ shall define the locus of material points constituting the \textsf{LV} boundary.

Since the liquid and all solid surfaces in Fig. \ref{fig:geom}(b) represent perfectly conducting material, the voltage potential therefore satisfies the following conditions:
\begin{align}
\phi(r,z,t) & = \phi_o > 0 \quad \textrm{on} ~z=\Gamma_\textsf{LV}(r,t) \\
\phi(r,z,t) & = 0 \quad \textrm{on surfaces of extractor electrode} \\
\phi(r,z,t) & = - 100 ~\textrm{V} ~~ \textrm{on surface of collector disk}~.
\end{align}
Along the central axis $r=0$ and domain boundary $r=400~\mu\textrm{m}$, the radial component of the electric field satisfies the conditions
\begin{align}
\!\!\!\!\frac{\partial \phi}{\partial r}& \Big(r=0, 0 \leq z \leq 300 ~\mu\textrm{m}, t \Big)=0 \\
\!\!\!\!\frac{\partial \phi}{\partial r}& \Big(r=400 ~\mu\textrm{m}, -200~\mu\textrm{m} \leq z \leq  300 ~\mu\textrm{m}, t \Big)=0~.
\end{align}
The liquid is modeled as an incompressible Newtonian fluid with density $\rho$, shear viscosity $\mu$ and surface tension $\gamma$. The velocity $\vec{\textrm{u}} = u(r,z,t)\,\hat{r} + w(r,z,t) \,\hat{z}$ and pressure $p(r,z,t)$ fields therefore satisfy the continuity and Navier-Stokes equations:
\begin{align}
\nabla \cdot \vec{\textrm{u}} &= 0
\label{eq:cont}\\
\rho\left[\frac{\partial \vec{\textrm{u}}}{\partial t} + \left(\vec{\textrm{u}}\cdot\nabla\right)\vec{\textrm{u}}\right] &= -\nabla p + \mu\nabla^2 \vec{\textrm{u}}~.
\label{eq:NS}
\end{align}
Symmetry about the central axis and conditions of no-slip and inpenetrability along elements representing liquid/solid (\textsf{LS}) boundaries requires
\begin{align}
\quad &u \Big(r\!=\!0, 0 \leq z \leq \Gamma_\textsf{LV}, t \Big)=0 \\
&\frac{\partial w}{\partial r} \Big(r\!=\!0, 0 \leq z \leq \Gamma_\textsf{LV}, t \Big)= 0 \\
\quad &\vec{\textrm{u}} \cdot \widehat{n} = \vec{\textrm{u}} \cdot \widehat{t}= 0 \quad \quad \textrm{on \textsf{LS} boundaries}.
\end{align}
The \textsf{LS} boundaries include the exterior surface of the bare needle and the surface of the solid substrate extending along the bottom of the computational cell. Vectors $\widehat{n}$ and $\widehat{t}$ here denote the unit normal and tangent vectors along \textsf{LS} surfaces.

The next set of boundary conditions are applied to the moving \textsf{LV} interface to ensure mass and momentum conservation assuming no chemical or other reactions  \cite{D12}. The vacuum domain is an inviscid medium and so continuity of the viscous shear stress across the \textsf{LV} interface simplifies to the form
\begin{equation}
\widehat{n} \cdot \widetilde{\mathcal{T}} \cdot \widehat{t}=0~\quad \textrm{at}~z=\Gamma_\textsf{LV}(r,t) ~,
\end{equation}
where $\widetilde{\mathcal{T}}=\mu [\nabla \vec{\textrm{u}} + (\nabla \vec{\textrm{u}})^\textsf{T}]$ denotes the deviatoric stress tensor on the liquid side and \textsf{T} denotes the matrix transpose. Here, $\widehat{n}$ and $\widehat{t}$ represent the outwardly pointing unit normal and unit tangent vectors along $\Gamma_\textsf{LV}(r,t)$. The level set function $\mathcal{F}(r,z,t) = z -\Gamma_\textsf{LV}(r,t)$ must satisfy the kinematic constraint
\begin{equation}
\frac{\partial \mathcal{F}}{\partial t} + \vec{\textrm{u}}_S \cdot \nabla \mathcal{F} =0~,
\label{eq:kinematicBC}
\end{equation}
where $\nabla_S=(\mathbb{I}-\widehat{n}\widehat{n}) \cdot \nabla$ is the surface gradient operator and $\mathbb{I}$ is the identity matrix. Equation (\ref{eq:kinematicBC}) can be recast in the more intuitive form
\begin{equation}
w \big(r,z,t \big) = \frac{\partial \Gamma}{\partial t} + u \big(r,z,t \big)~ \frac{\partial \Gamma}{\partial r} \quad \textrm{at}~ z=\Gamma_\textsf{LV}(r,t)~.
\end{equation}
Finally, the local net pressure $p(r,t)$ acting on a surface element \textsf{LV} with local mean curvature $\mathcal{K}_\textsf{LV}(r,z,t) \equiv -1/2(\nabla_S \cdot \widehat{n})$ is made to satisfy the normal stress condition:
\begin{equation}
p\!=\!-2\,\gamma \,\mathcal{K}_\textsf{LV} -\frac{\epsilon_o}{2} E^2_n + \widehat{n}\cdot\widetilde{\mathcal{T}}\cdot\widehat{n} \quad \textrm{at}~z=\Gamma_\textsf{LV}(r,t)~.
\label{eq:BCpressure}
\end{equation}
Terms to the right of the equal sign represent the capillary, Maxwell and viscous normal stresses, respectively. Since the surface of any perfectly conducting material such as the liquid layer here can only support a normally oriented field vector, the only contribution to the Maxwell stress is the normal field component $E_n$.
\vspace{-0.1in}
\subsection{Scaling variables}
\label{subsec:eqbc}
\vspace{-1em}
For obvious reasons, our numerical study of the model in  Fig. \ref{fig:geom} was conducted using a geometry and other variables specified in dimensional units. To broaden applicability of the results, the final composite map of all liquid patterns generated is linked to the initial Reynolds and Weber numbers through an appropriate and consistent set of scalings. The choice of scaling variables and dimensionless numbers in Table \ref{tbl:scalings} stems directly from a dimensional analysis of the Navier-Stokes equation, Laplace equation and the normal stress and kinematic conditions at the \textsf{LV} interface. The Reynolds and Weber numbers which emerge naturally from that exercise highlight the influence of the input variables $(h_o, r_p, \phi_o)$. We note that in this study, the maximum Reynolds numbers  defined generally as $\rho w z/\mu$, evaluated at the protrusion apex at the field evaporation point, remained within the range $Re \lessapprox 3 \times 10^3$.
\begin{table}[!htb]
\small
\setlength{\tabcolsep}{1pt}
\renewcommand{\arraystretch}{1.2}
\begin{tabular}{l}
\hline
\hline \\ [-8 pt]
\quad \quad \quad \quad Scaling variables
\vspace{0.02 in}\\
\hline \\ [-8 pt]
\quad \quad \quad \quad $r_c = r_p + h_o$\\
\quad \quad \quad \quad $z_c = h_o$\\
\quad \quad \quad \quad $u_c = (r_c/z_c) w_c$ \\
\quad \quad \quad \quad $t_c = z_c/w_c$ \\
\quad \quad \quad \quad $\phi_c = \phi_o$ \\
\quad \quad \quad \quad $E_c = \phi_c/r_c$ \\
\quad \quad \quad \quad $p_c = \rho w^2_c = \varepsilon_o \, E^2_c/2$ \\
[0.5em]
\hline \\ [-8 pt]
\quad \quad \quad \quad Dimensionless numbers
\vspace{0.02 in}\\
\hline \\ [-8 pt]
\quad \quad $\textsf{Re}=\dfrac{\rho w_c z_c}{\mu} = \sqrt{\dfrac{\rho \varepsilon_o}{2 \mu^2}} \left(\dfrac{\phi_o}{r_p+h_o}\right) h_o$ \\[0.8em]
\quad \quad $\textsf{We}=\dfrac{p_c r^2_c}{\gamma z_c} = \dfrac{\varepsilon_o}{2 \gamma} \dfrac{\phi^2_o}{h_o}$\\[0.8em]
\quad \quad $\textsf{Bo}=\dfrac{2 \rho g h_o}{p_c} = \dfrac{2 \rho g}{\varepsilon_o} \dfrac{h_o \, (r_p + h_o)^2}{\phi^2_o}$\\[0.8em]
\hline
\hline
\end{tabular}
\caption{Scaling variables and dimensionless numbers for textsf{mLMIS} model \cite{FN1}.}
\label{tbl:scalings}
\end{table}

\subsection{Terminology}
\label{subsec:term}
\vspace{-1em}
To simplify descriptions of the liquid shapes in Section \ref{sec:numericalresults}, we introduce the following terminology and notation accompanying the model in Fig. \ref{fig:geom}(b). The word \textit{tip} shall refer exclusively to the coordinate point $(r,z) = (0,0)$ on the bare surface of the paraboloid needle. Likewise, the  descriptor \textit{liquid apex} shall refer exclusively to the location on a \textsf{LV} interface at a given time where the mean curvature is largest. For the initial wetting layer, that coordinate is therefore $(r,z) = (0, h_o)$. As the systems evolves, the liquid apex of the dominant protrusion can shift radially depending on flow conditions. The descriptor \textit{axial protrusion} is reserved for a single protuberance which remains centered about the axis of symmetry up to the final time. In Section \ref{sec:ehdpatterns} we introduce additional descriptors for various protrusion patterns which formed off-axis.

\section{Computational Details}
\label{subsec:alg}
\vspace{-1em}
Finite element simulations were conducted using an  Arbitrary Lagrangian-Eulerian (ALE) moving mesh algorithm  \cite{FN2}. The ALE method was found to render stable evolution of the most rapidly accelerating \textsf{LV} interfaces while preserving fine details of the shape and flow in regions of very high curvature. Delaunay triangulation helped resolve distortions near the \textsf{LV } interface, which depending on the input variables could sometimes include both large scale undulations and sharp cuspidal features. At each time step of the simulation, the voltage potential $\phi(r,z,t)$ within the vacuum domain and along the \textsf{LV} interface was updated according to the local position and velocity of a moving boundary mesh. Laplacian mesh smoothing was used to determine the position of interior mesh nodes in domains undergoing free displacement in order to ensure smooth and accurate deformation. Meshes were reconstituted whenever the mesh quality of the most distorted element fell below a user defined criterion. In the interior regions of the liquid domain, quadratic Lagrange elements were used for computing velocity and electric potential fields while linear elements were used for the pressure field (i.e. so-called P2 + P1 mixed order discretization). Cubic Lagrange elements were used along the \textsf{LV} interface to ensure stable progression in regions prone to very high field strengths.

The finest meshes were applied to the boundary regions  adjacent to the needle surface and \textsf{LV} interface. The initial mesh element size in these regions was determined from setting the mesh curvature factor (i.e. ratio of the size of boundary elements to the local curvature of the geometric boundary) to a very small value (0.01). Mesh convergence tests were also carried out to establish a suitable minimum element size (5 nm) and relative tolerance level for numerical stability ($10^{-5}$). As a point of reference, this minimum element size is approximately 20 times larger than the atomic diameter of gallium (0.26 nm \cite{S64}), ensuring the validity of the continuum approximation intrinsic to the formulation of the EHD equations. Such small mesh curvature factor, coupled with a minimum of three mesh layers in slender regions of high curvature, allowed more reliable measurements of the mean curvature of apical protrusions at the field evaporation point. The maximum mesh element size in the densest region near the \textsf{LV} interface was set to 14 $\mu$m; in the sparser distributions of the vacuum domain and interface regions with relatively small interfacial curvature, the maximum was set to $h_o/2$. The total number of elements spanning the vacuum and liquid domains ranged anywhere from about $3 \times 10^4$ to $3 \times 10^5$ depending on the input parameters $(h_o, r_p, \phi_o)$. In general, simulations with the smallest ratios $h^2_o/(r_p + h_o)^2$ required the most mesh elements.

Time integration was carried out by implicit backward differentiation (BDF method), which allowed the integration order and time stepping interval to be varied adaptively for numerical stability. At each time step, variables were updated using an iteratively damped Newton's method. Solutions of the linearized equations for the fully coupled EHD system were obtained using the direct solver PARDISO \cite{SG04}. The voltage potentials along the surfaces of the \textsf{LV} interface and downstream collector disk  were initiated by a ramp function with an extremely small rise time $t_o=10^{-12}~\textrm{sec}$. This value $t_o$ was chosen to be many orders of magnitude smaller than the measured time intervals $\mathcal{O}(10^{-9}) - \mathcal{O}(10^{-7}) ~\textrm{sec}$ for the apex of a  dominant protrusion to reach the field evaporation point. The ramp function was found to expedite time stepping for initiating motion of the \textsf{LV} interface.

Simulations were terminated by a stop condition which was imposed whenever any point on the \textsf{LV} interface reached the field evaporation point, which in this study was set to $E^\ast = 5~\textrm{GV/m}$, representative of  molten gallium \cite{S69,CR79,IT80,PM91}. In a handful of runs with input values designed to explore formation of multiple protrusions, the initial field strength $E_o$ was allowed to exceed $E^\ast$ in order to gather additional information relevant to EHD instabilities. The findings reported below are based on examination of over 180 systems. The full set of measurements are provided in Ref. [\onlinecite{TI26}].

\section{Numerical results}
\label{sec:numericalresults}
\vspace{-1em}
Before describing the liquid patterns generated in any detail, we highlight some general features of the initial electric field distribution surrounding the wetted needle in Fig. \ref{fig:geom}.
\subsection{Initial electric field distribution}
\label{sec:initE}
\begin{figure}[!htbp]
\includegraphics{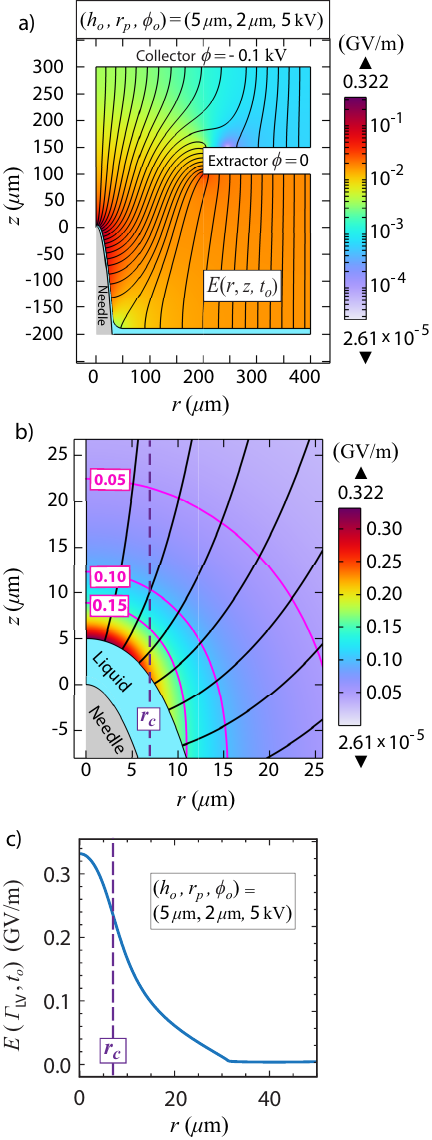}
\caption{Electrostatic simulation of electric field distribution $E(r,z)$ for input values $(h_o, r_p, \phi_o) = (5~\mu\textrm{m}, 2~\mu\textrm{m}, 5~\textrm{kV})$. (a) Field strength (color) with field lines (black). (b) Magnified view near tip; contour lines (magenta) showing  selected field values (GV/m). (c) Decay in field strength $E(\Gamma_\textsf{LV}(r), t_o)$ with increasing $r$.}
\label{fig:initE}
\end{figure}

The example in Figure \ref{fig:initE} is intended to highlight some key features of the initial field distribution obtained from simple electrostatic simulations. Similar general features as described below were observed for other parameter values. As expected, the field lines are normally oriented and terminate at the surfaces of all perfectly conducting media (i.e. LV interface and surfaces of extractor electrode and collector disk). By design, the field lines near the initial liquid apex exhibit strong vertical collimation up to the collector disk. The magnified view in Fig. \ref{fig:initE}(b) confirms that the region of highest field strength (red area) is concentrated within a radius of about $r_c=r_p + h_o$. Recall from Eq. (\ref{eq:liqtipmeancurv}) that this length scale defines the curvature radius of the initial uniform liquid layer at $r=0$. The curve in Fig. \ref{fig:initE}(c) confirms rapid decay of the field strength $E(\Gamma_\textsf{LV})$ with increasing radius from the central axis. We note for later purposes, the inflection in the curve in the vicinity of $r=r_c$.

\begin{figure}[!htbp]
\includegraphics{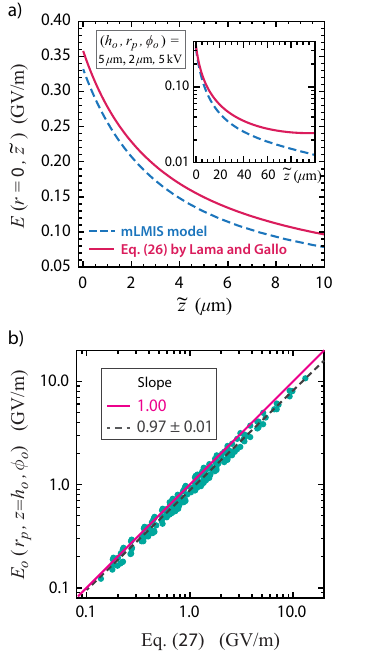}
\caption{(a) Electric field strength along central axis $E(r=0, \tilde{z})$ plotted against Lama and Gallo result in Eq. (\ref{eq:LGshapefactor}) for $(h_o, r_p, \phi_o)=(5~\mu\textrm{m}, 2~\mu\textrm{m}, 5~\textrm{kV})$. (b) Correlation between all measurements $E_o(r=0, z=h_o)$ in this work and Eq. (\ref{eq:LGshapefactor}). Slope $0.97 \pm 0.01$ from least squares fit.}
\label{fig:LGcomp}
\end{figure}

In their study of Trichel pulses, Lama and Gallo \cite{LG74} offer an analysis of a capacitor system consisting of a slender perfectly conducting bare \textit{circular hyperboloid} needle at constant voltage $\phi_o$. In that work, the needle axis, aligned with the longitudinal coordinate $\tilde{z}$ where $\tilde{z}=0$ coincides with the bare needle tip, is oriented perpendicularly to a solid (i.e. apertureless) planar electrode at ground potential. The derivation requires that both the average needle radius and the needle tip curvature radius $r_o$ be far smaller than the distance $\widetilde{d}$ between the tip and electrode. Their expression for the electric field strength along the central axis with increasing distance from the bare tip is given by
\begin{equation}
E_{LG}(r=0, \widetilde{z}) =
\frac{2}{\ln(4 \widetilde{d}/r_o)} \frac{\phi_o ~ \widetilde{d}}
{\widetilde{d}(2 \widetilde{z} + r_o)-\widetilde{z}^2}~.
\label{eq:LGsoln}
\end{equation}
Since the liquid and needle in the \textsf{mLMIS} model are both perfectly conducting media, we make connection to Eq. (\ref{eq:LGsoln}) through the change of variables  $\widetilde{z} = z-h_o$, $\widetilde{d} = d - h_o$ with $d=200~\mu\textrm{m}$ [see Fig. \ref{fig:geom}(b)] and $r_o = r_p + h_o$. The plot in Fig. \ref{fig:LGcomp}(a) shows a comparison between the Lama and Gallo result and the simulations of the system in Fig. \ref{fig:initE} with increasing distance from the wetted tip. The inset in Fig. \ref{eq:LGshapefactor} indicates the degree of deviation in the region near the needle tip. The fact that the numerical results fall increasingly below Eq. (\ref{eq:LGsoln}) with increasing $\tilde{z}$ suggests that the dominant source of the deviation is the presence of the aperture in the extractor electrode which obviously lowers the field strength values along the central axis (and elsewhere). In this particular example, the deviation at the wetted tip is only about $8\%$ but increases to about $50 \%$ close to the center of the aperture.

Expressed in terms of our coordinate variables, the analytic relation by Lama and Gallo for the initial field strength at the wetted tip of a \textit{circular hyperboloid} needle and \textit{apertureless} electrode reduces to the expression
\begin{equation}
E_{LG}(r=0,z=h_o)\!=\!\frac{2}
{\ln \left[\dfrac{4 (d \!-\! h_o)}{r_p \!+\! h_o} \right]} \!\left(\dfrac{\phi_o}{r_p \!+\! h_o}\right)~.
\label{eq:LGshapefactor}
\end{equation}
In deriving this expression, the authors noted that the first term in Eq. (\ref{eq:LGshapefactor}) is merely a weak shape factor multiplying the characteristic field strength $\phi_o/(r_p + h_o)$ in the second term. For the parameter range in our study, the shape factor ranged from 0.24 to 0.46 and the apex field strength from 0.25 GV/m to 3.92 GV/m. The data points in Fig. \ref{fig:LGcomp}(b) reflect measurements covering all sets of input values $(h_o, r_p, \phi_o)$. We note the strong correspondence with Eq.\ (\ref{eq:LGshapefactor}) despite the different systems. The  correspondence weakens somewhat for input values generating the highest field strengths.

In examining Eq. (\ref{eq:LGsoln}), Lama and Gallo realized that the form shown bears close similarity to the relation for a simple line charge perpendicular to a grounded plane for line lengths much longer than the line tip-to-plane distance. That observation confirmed that the detailed shape of the needle is unimportant so long as the approximations noted above are satisfied. We confirmed that the \textsf{mLMIS} system in our study satisfies those approximations. Lama and Gallo also noted that any deviations caused by the shape of a needle (e.g. circular hyperboloid versus circular paraboloid) become significant only at distances far from the needle tip. And therefore, the characteristic field strength is primarily determined by the curvature radius of the tip. For the model in our study, their result therefore suggests that the initial field strength at the wetted tip is controlled by the curvature radius $r_p + h_o$ of the initial liquid layer modulated by a weak shape factor. Their model therefore offers a good first order approximation for $E_o$ without having to rely on numerical simulations.
\subsection{Electrified Liquid Patterns on \textsf{mLMIS} Needles}
\label{sec:ehdpatterns}
\begin{figure}[!htbp]
\centering
\includegraphics{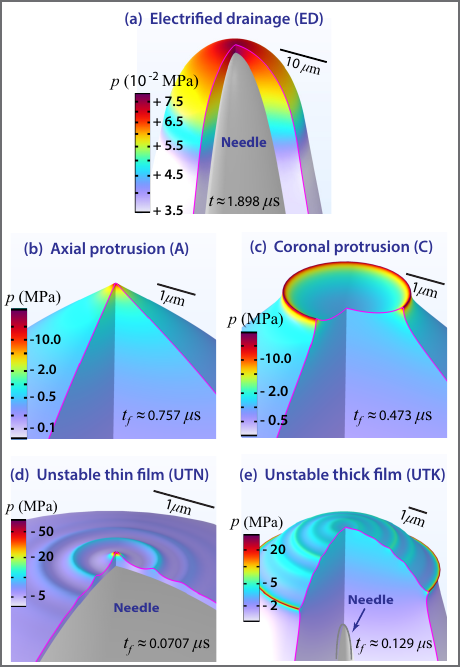}
\caption{Examples illustrating five liquid patterns generated by \textsf{mLMIS} model in Fig. \ref{fig:geom} with input values listed in Table \ref{tbl:cases}). Undulatory curves (magenta) highlight boundary of \textsf{LV} interface (highlighted by $90^\circ$ slice cutout). Color map signifies net pressure acting on \textsf{LV} interface.}
\label{fig:5flows}
\end{figure}

\vspace{-1em}
The simulations in this study generated the five liquid patterns shown in Fig. \ref{fig:5flows}; input values for these specific examples are listed in Table \ref{tbl:cases}. Figures \ref{fig:5flows}(b)-(e) reflect the shapes at the final time $t_f$ when the field strength at the apex of the dominant protrusion attained the value $E^\ast$. In this work, we denote these patterns as follows: (a) electrified drainage (\textsf{ED}) representing a draining film and therefore no protrusion development, (b) axial protrusion (\textsf{A}) representing growth of a single protuberance on the central axis, (c) coronal protrusion (\textsf{C}) representing growth of an off-axis circular ridge and (d) unstable thin (\textsf{UTN}) and (e) unstable thick (\textsf{UTK}) liquid layers. As expected, the net interface pressures $p$ indicated by the color map are positive for ED and negative for all other cases since film acceleration toward the extractor requires that the flow be dominated by the negative Maxwell pressure. To gain appreciation for the extremely small times scales in the \textsf{mLMIS} model, we note that the termination times $t_f$ for all systems in this study ranged from just nanoseconds to some tens of microseconds. We also observed that once a leading protrusion formed, it rapidly accelerated toward the center of the extractor, outpacing all other motion due to self-amplification of the local field strength at the sharpening apex. As will be demonstrated in subsequent sections however, the net protrusion displacement was never more than a few microns - and sometimes much less.

The images in Fig. \ref{fig:5flows}(a)-(c) were chosen to reflect systems with identical values $h_o$ and $r_p$ but increasing potential $\phi_o$. These examples therefore demonstrate transition from a net downward flow and no protrusion formation to a single axial protrusion to an off-axis circular ridge resembling a coronal ring. The radius of the ring in all cases was always far smaller than the extractor aperture radius of $200~\mu\textrm{m}$. The \textsf{ED} profile in (a) results from insufficient  applied potential, which generates Maxwell pressures too small to outweigh drainage and thinning from capillary stresses induced by the high negative curvature of the liquid layer near the needle tip. The net positive pressure acting on the liquid interface decreases rapidly with increasing distance from the central axis reflecting the reduction in mean curvature away from the tip. Note that the net pressure in (a) is one to two orders of magnitude smaller than that shown in Figs. \ref{fig:5flows}(b) - (e) since protrusion formation requires much higher Maxwell stresses to overcome the negative flux contribution resulting from the curvature profile of the paraboloid needle.

The undulation patterns in Fig. \ref{fig:5flows}(d) and (e) are reminiscent of EHD instabilities in a thin and thick initially flat layer of perfectly conducting liquid under the influence of Maxwell, capillary and gravitational  forces \cite{DW93,DW95}. While the dominant peak in (d) formed at $r=0$ and in (e) at the trailing edge of the waveform, different combinations of $(h_o, r_p, \phi_o)$ led to its formation at locations in between these two limits. As indicated in Table \ref{tbl:cases}, the termination time $t_f$ in (d) was much shorter than the other examples. The main reason for this is that the  initial field strength at the wetted tip $E_o$ was the largest and so the protrusion apex required the least time to reach the limit $E^\ast$. For purposes of this study, we shall distinguish between the so-called thin and thick film regimes by appealing to the simple criterion $h_o/r_p < 1$ and $h_o/r_p \geq 1$, respectively. More discussion of these criteria appears in Sections \ref{subsec:UTN} and \label{sec:ReWeMap}. For identical values $(h_o, r_p)$, thin and thick films responded differently to an increase in applied potential. For the example in (d) where $h_o/r_p = 0.1/5.0 = 0.02$, the liquid pattern transitioned from \textsf{ED} (2.5 - 3.0 kV) $\rightarrow$ \textsf{A} (5.0 - 12.5 kV) $\rightarrow$ \textsf{UTN} (15 - 20 kV). By contrast, in example (e) for which $h_o/r_p = 5.0/0.1 = 50$, the pattern sequence was instead \textsf{ED} (2.0 kV) $\rightarrow$ \textsf{A} (2.5 - 3.0 kV) $\rightarrow$ \textsf{C} (4.0 - 7.5 kV) $\rightarrow$ \textsf{UTK} (10 - 155 kV). Many other examples of pattern transitions can be found in Ref. [\onlinecite{TI26}], which followed these or other sequences. The reason for the different behavior is complex since these instabilities are generated from different accelerating base states.

The material below in Sections \ref{subsec:ED} - \ref{subsec:UTN} offers more in-depth analysis of the liquid patterns in Fig. \ref{fig:5flows}. This information is intended to highlight special features extracted from high resolution images of the interface function and associated velocity fields. Measurements of numerous properties for all liquid configurations generated in this study can be found in Ref. [\onlinecite{TI26}].
\begin{table}[!htb]
\footnotesize
\centering
\setlength{\tabcolsep}{0.5pt}
\begin{tabular}{lccccccc}
\hline
\hline
& & & & & & &\\[-1.5ex]
\multicolumn{1}{c}{Liquid shape} & \multicolumn{1}{c}{$h_o$} & \multicolumn{1}{c}{$r_p$} & \multicolumn{1}{c}{$\phi_o$} & \multicolumn{1}{c}{$E_o$} &
\multicolumn{1}{c}{$t_f$} & \multicolumn{1}{c}{\textsf{Re}} & \multicolumn{1}{c}{\textsf{We}}\\[0.3em]
& \multicolumn{1}{c}{($\mu$m)} & \multicolumn{1}{c}{($\mu$m)} & \multicolumn{1}{c}{(kV)} & \multicolumn{1}{c}{(GV/m)} & \multicolumn{1}{c}{(ns)} & \multicolumn{1}{c}{$-$} & \multicolumn{1}{c}{$-$} \\[0.2 em]
\hline \\[0.2em]
Electrified drainage (\textsf{ED}) & 5.0 & 2.0 & 2.5 & 0.17 & 4000 & 151 & 8 \\
Axial (\textsf{A}) & 5.0 & 2.0 & 5.0 & 0.33 & 757 & 303 & 31 \\
Coronal (\textsf{C}) & 5.0 & 2.0 & 7.5 & 0.50 & 473 & 454 & 69 \\
Unstable thin film (\textsf{UTN}) & 0.1 & 5.0 & 17.5 & 1.25 & 70.7 & 29 & 18900\\
Unstable thick film (\textsf{UTK}) & 5.0 & 0.1 & 10.0 & 0.97 & 128 & 830 & 123 \\[1ex]
\hline
\hline
\end{tabular}
\caption{Numerical values for examples in Fig. \ref{fig:5flows}.}
\label{tbl:cases}
\end{table}

\subsubsection{Electrified drainage flow {(\textsf{ED})}}
\label{subsec:ED}
\vspace{-1em}
\begin{figure}[!htbp]
\centering
\includegraphics{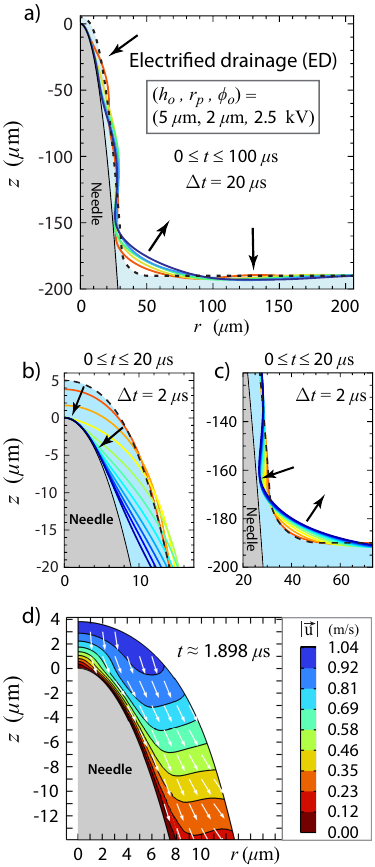}
\caption{(a) Evolution of \textsf{LV} interface in electrified draining film (\textsf{ED}) for $0 \leq t \leq 100\,\mu\textrm{s}$ for $(h_o, r_p, \phi_o) = (5\,\mu\textrm{m}, 2\,\mu\textrm{m}, 2.5\,\textrm{kV})$ at intervals $\Delta t= 20\,\mu\textrm{s}$. Measured $E_o = 0.17~\textrm{GV/m}$. Magnified views near (b) needle tip and (c) reservoir meniscus for $0 \leq t \leq 20~\mu\textrm{s}$ at intervals $\Delta t = 2~ \mu\textrm{s}$.  (d) Flow speed and direction near needle tip at early time $t=1.898\,\mu\textrm{s}$.}
\label{fig:drainage}
\end{figure}
The images in Fig. \ref{fig:drainage} depict the interface shape, motion and flow speed distribution associated with the drainage of an electrified film from the needle tip. The magnified images in Fig. \ref{fig:drainage}(b) and (c) reveal that the process is initiated by the rapid thinning  near the wetted tip. This behavior is anticipated from Eq. (\ref{eq:meancurvliq}), where the highest initial value of the negative mean curvature occurs in the region near the  central axis. And as the drainage process continues, the liquid film in that region becomes progressively thinner and its mean curvature more closely approaches that of the bare wetted tip. The thickening process near the needle base can also be understood from the fact that the initial liquid layer in that region exhibits maximum initial positive mean curvature. However, since liquid flow is driven by gradients in the local mean curvature of the evolving \textsf{LV} interface, which in turn also influences the local field strength, details of the EHD process are not so easy to intuit.

The motion of the \textsf{LV} interface in Fig.\ \ref{fig:drainage}(b) confirms that as the liquid layer progressively thins such that viscous shear stresses increase, the speed of the receding \textsf{LV} interface appears to slow considerably. Unlike the other liquid patterns to be discussed, the general flow speeds in Fig. \ref{fig:drainage}(d) and all other cases of \textsf{ED} flow examined, are far smaller due to the fact that the Maxwell stresses do not dominate the process. And while the speed of the receding interface is highest at the wetted  tip - here of the order of a meter per second, the speed  decreases substantially just a short distance downstream. While beyond the scope of this study, it is clear that operating variables causing electrified drainage raise concern over potential dewetting and rupture of the liquid layer. As noted in the Introduction however, the typical etching process used to sharpen the tip of micro- and macroemitter needles imbues the exterior substrate with a small degree of surface roughness to hold onto a wetting layer at least as thick.
\subsubsection{Axial protrusion {(\textsf{A})}}
\begin{figure}[!htbp]
\centering
\includegraphics{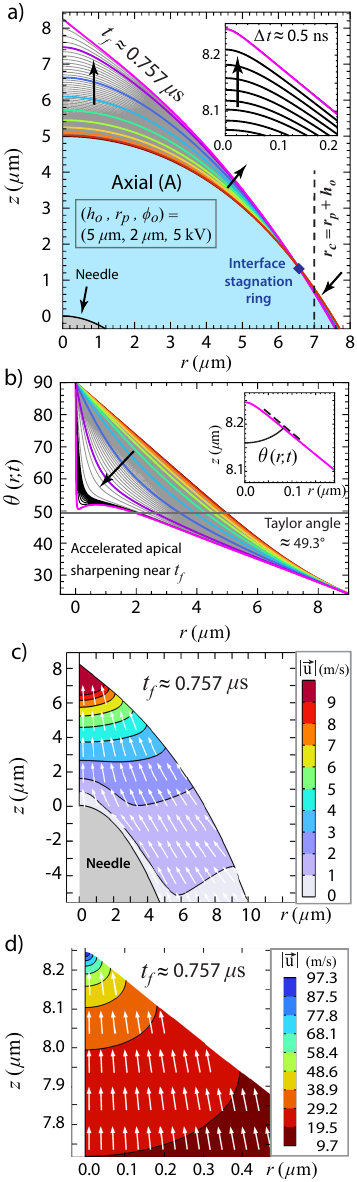}
\caption{(a) Acceleration of axial protrusion (\textsf{A}) toward field evaporation point (magenta curve) for
$(h_o, r_p, \phi_o)=(5~\mu\textrm{m}, 2~\mu\textrm{m}, 5~\textrm{kV})$ at intervals $\Delta t$ of $0.01~\mu\textrm{s}$ (grey), $0.09~\mu\textrm{s}$ (color) and 0.5 ns (inset). Measured $E_o = 0.33~\textrm{GV/m}$. (b) Interior half angle $\theta(r,t)$ from local interface slope (dashed line); line colors and intervals same as in  (a). (c) Flow speed and direction at $t_f$. (d) Magnified image of liquid apex.}
\label{fig:Amode}
\end{figure}

\vspace{-1em}
The example in Fig. \ref{fig:Amode} illustrates several features common to the formation and growth of an axial protrusion - that is, a single protrusion whose apex advances along the central axis. The profiles of the \textsf{LV} interface in Fig. \ref{fig:Amode}(a) confirm extremely rapid acceleration, which becomes especially pronounced upon approach to the field evaporation point at $t_f$. There also develops an interface stagnation ring several microns away from the central axis. This ring  indicates the location which undergoes a reversal in flow direction from outwardly normal above the ring to inwardly normal below it. In this example, the radius of the ring is just slightly smaller than the characteristic radius $r_c=r_p + h_o$, which appears to mark the boundary radius within which the flow direction is net positive.
\begin{figure}[!htbp]
\centering
\includegraphics{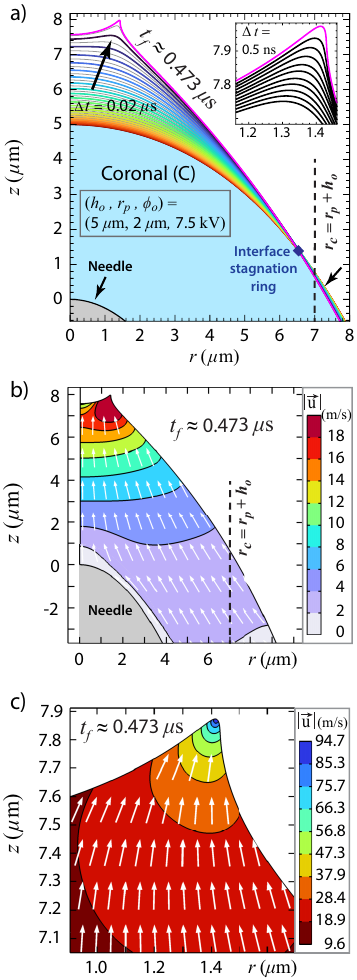}
\caption{(a) Acceleration of coronal protrusion (\textsf{C}) toward field evaporation point (magenta curve) for $(h_o, r_p, \phi_o) = (5~\mu\textrm{m}, 2~\mu\textrm{m}, 7.5~\textrm{kV})$ at intervals $\Delta t$ of $0.01~\mu\textrm{s}$ (grey), $0.02~\mu\textrm{s}$ (color) and $0.5~\textrm{ns}$ (inset). Measured
$E_o = 0.50~\textrm{GV/m}$. (b) Flow speed and direction at $t_f$. (c) Magnified view of protrusion in (c).}
\label{fig:Cmode}
\end{figure}
Plotted in Fig. \ref{fig:Amode}(b) are measurements of the interior half angle $\theta(r,t)$ near the protrusion apex, extracted from the relation
\begin{equation}
\tan \theta(r,t) = \bigg | \left (\frac{\partial \Gamma_\textsf{LV}}{\partial r} \right)^{-1} \bigg|~,
\label{eq:omega}
\end{equation}
by central finite difference.

The curve $\theta(r,t)$ intersects the Taylor angle \cite{T64} $\theta_T \approx  49.3^\circ$ only at a single point. As the protrusion evolves in time, this intersection point moves closer to the central axis. This behavior can be seen from Fig. \ref{fig:Amode}(a) in which the initially rounded protrusion sharpens in time due to self-reinforcement of the local field in the apical region. As detailed further in Section \ref{sec:tippowerlaw}, this non-equilibrium process undergoes faster and faster acceleration as $t \rightarrow t_f$. For those less familiar with the tip sharpening process, the interface shapes near the apex region are known as dynamic cones in contrast to the static equilibrium shapes known as Taylor cones \cite{T64}. For reference, measurements \cite{TI26} of the curvature radii at the apex of axial protrusions at $t=t_f$ generated in this study ranged from 17.3 to 41.8 nm.

The late stage behavior in Fig. \ref{fig:Amode}(b) exhibits quasi-collapse of the curves $\theta(r,t \rightarrow t_f)$, similar to that reported in other simulations of EHD apical sharpening in inviscid and viscous fluids describing a spherical droplet, a semi-infinite liquid layer or finite layer on a flat substrate \cite{Z01,SZ04,BT11,AT19,ZT21}. Zubarev \cite{Z01} was the first to demonstrate theoretically why the late stage of EHD protrusion in the inviscid limit is governed by a self-similar process which drives the system toward finite type blowup. His analysis revealed the existence of distinct power law exponents governing this runaway process, which determine the rate of self-amplification of the field strength, fluid velocity and mean interface curvature at the liquid apex. Once a protrusion develops, the system rapidly loses memory of the initial conditions and is instead controlled only by the local field variables, whose values far exceed those characterizing the initial state of the liquid layer. Subsequent work \cite{SZ04,AT19,ZT21} has confirmed this behavior in viscous fluids as well; the corresponding exponents are somewhat larger than in the inviscid limit due to the influence of viscous normal and shear stresses.

In recent work, Zubarev has analyzed the influence of viscous stresses in a perfectly conducting fluid near the pinnacle of an apical protrusion \cite{Z24}. The elegant analysis derives from an insightful argument based on the EHD dispersion relation \cite{DW93,DW95} governing the maximum growth rate of a small perturbation in an otherwise flat horizontal layer of fluid subject to a uniform normal electric field. By examining the relations governing the  intrinsic length and time scales of the fastest growing linearly unstable mode, he demonstrates that when the local electric field strength becomes sufficiently large (i.e. about $10~\textrm{GV/m}$) such the apex curvature radius narrows to a few tens of nanometers, the viscous contribution limits the internal half-angle to a value $\theta(r,t) \approx16.6^\circ$. In our study, the field evaporation point was set to $E^\ast = 5~\textrm{GV/m}$. As a result, the smallest measured value for $\theta(r,t_f)$ for an apical protrusion was only $42^\circ$, obtained for input values $(h_o, r_p, \phi_o) = (0.2\,\mu\textrm{m}, 1.0\,\mu\textrm{m}, 2.5\,\textrm{kV})$ with $E_o = 0.55\,\textrm{GV/m}$. In a future study, we plan on testing   Zubarev's prediction using the simpler geometry in Ref. \onlinecite{AT19} in order to ensure numerical stability down to the smallest length scales necessary.

The curves in Fig. \ref{fig:Amode}(b) reveal a local minimum near the central axis measured to be $\theta(r_f,t_f)=\theta(0.0951\,\mu\textrm{m}, 0.757\,\mu\textrm{s}) \approx 50.6^\circ$. This reflects the radial coordinate in the apical region defining the steepest slope achieved at field evaporation point. With increasing distance $r$ from the central axis, the curve $\theta(r, t\rightarrow t_f)$ undergoes a sharp and significant reduction followed by a more gradual and quasi-linear decrease. While additional studies need to be conducted to understand the influence of $h_o/r_p$ and $\phi_o$ on the location of the local minimum at $t_f$, we note that roughly a quarter of cases which generated axial protrusions did not exhibit a local minimum in $\theta(r_f,t_f)$ but instead a sharp and then more gradual reduction in $\theta(r)$. Of course, different behavior is expected if the field evaporation point were set to a higher value.

Shown in Fig. \ref{fig:Amode} (c) is a color map indicating  the flow speed (coarse resolution) and flow direction at $t_f$. The higher resolution image in Fig. \ref{fig:Amode} (d) highlights the unidirectional character of the flow in the apical region, which here is oriented closely toward  the vertical axis. Similar vertical alignment was reported in EHD simulations of semi-infinite inviscid fluids \cite{ZT21} subject to significant inertial forces. In Fig. \ref{fig:Amode}(d), the flow speed of the apex is about 100 m/s. This remarkably high speed achieved from rest occurred in under a microsecond such that the average acceleration was of the order of $10^8~\textrm{m}/\textrm{sec}^2$. As seen in Fig. \ref{fig:Amode} (c), such enormous acceleration generates a submicron boundary layer (grey region) which ranges from $0 < r \lesssim r_p + h_o$.
\vspace{-1em}
\subsubsection{Coronal protrusion {(\textsf{C})}}
\label{subsec:cor}
\vspace{-1em}
The example in Fig. \ref{fig:Cmode} illustrates features common to the formation and evolution of a coronal protrusion - that is, a single off-axis circular ring. The profiles in (a) demonstrate increasing acceleration as $t \rightarrow t_f$; here, the motion terminates in less than half a microsecond. The radius of the portion of fluid  undergoing rapid growth and apical sharpening seems once again contained within an approximate value $r_p + h_o$. Similar to the example of an axial protrusion, here too there develops an interface stagnation ring where the \textsf{LV} boundary undergoes reversal from net upward to net downward flow as the radius traverses this point.

The strong vertical collimation of the flow field in Fig.\ref{fig:Cmode}(b)-(c) suggest strong inertial forces  concentrated within the apical region of the coronal ring.  The average acceleration there is of the order of $10^8~\textrm{m}/\textrm{sec}^2$, highlighting the extreme nature of the governing forces there. The flow therefore strongly veers toward the liquid apex under the influence of extremely large Maxwell stresses representative of the sharpening apex. In response to such high acceleration, there develops a slender boundary layer (grey region) extending throughout the region $0 < r \lessapprox r_p + h_o$. The entries in Table \ref{tbl:cases} can be used to compare the Reynolds and Weber numbers for the coronal versus axial protrusion, both generated with identical values $(h_o, r_p)$ but different values $\phi_o$, which therefore generate different values $E_o$. The increase in $E_o$ solely due to an increase in applied potential, shifts protrusion formation off-axis. The flow is rather complex however, and so general conclusions can only be safety drawn from the composite diagram in Fig. \ref{sec:ReWeMap}.
\vspace{-0.1 in}
\subsubsection{Unstable thin layer {(\textsf{UTN})}}
\label{subsec:UTN}
\vspace{-1em}
Next we describe common features observed in the formation and development of two types of undulation waveforms, both exhibiting amplitude modulation. These shapes result from linear instabilities influenced by the gradient in mean curvature of the underlying needle substrate.  A comprehensive analysis of EHD instabilities in flat layer inviscid and viscous systems of perfectly conducting fluid under the influence of gravity and a normal uniform electric field can be found in the work of deSurgy and co-workers \cite{DW93,DW95}. There, they derive the general dispersion relation for the fastest growing linearly unstable mode in the thin and thick layer regime, which incorporates all limiting forms previously investigated \cite{T35,F36,TM65,M61,M81,N77}. In their analysis, they distinguish the thin and thick regimes according to the ratios $(h_o/\lambda_o) \lessgtr 1$, where $\lambda_o$ is the wavelength of the maximally unstable mode. In a forthcoming study, we offer a detailed analysis of the instability waveforms in our \textsf{mLMIS} model. For the purpose of this current study, we apply the simpler criterion
\begin{equation}
\label{eq:simpleratio}
\frac{h_o}{r_p} =
\begin{cases}
&< 1 \quad \quad \textrm{Unstable thin film (\textsf{UTN})}\\
&\geq 1 \quad \quad \textrm{Unstable thick film (\textsf{UTK})}~,
\end{cases}
\end{equation}
which can be re-expressed by the ratio
\begin{equation}
\label{eq:alpharatio}
\alpha = \left(\frac{h_o}{r_p+h_o} \right)^2=
\begin{cases}
&< 0.25 \quad \quad \textsf{UTN}\\
&\geq 0.25 \quad \quad \textsf{UTK}~.
\end{cases}
\end{equation}
This ratio should be familiar to some since it represents an analog of the perturbation ratio used in linear stability analysis of a liquid film on a flat substrate in the long wavelength limit (sometimes also called the lubrication or slender layer approximation). Of course, the  numerical value reflecting the transition from thin to thick films is somewhat arbitrary and can vary among researchers to some degree. In Ref. [\onlinecite{TI26}], we list the values of $\alpha$ for all liquid patterns generated - whether stable or unstable - since that parameter proves useful to the more general analysis in Section \ref{sec:ReWeMap}.

For the example in Fig. \ref{fig:UTN}, $h_o/r_p = 0.2$ or likewise, $\alpha \approx 3.85 \times 10^{-4}$. Triggering this instability required a minimum applied potential of 15 kV. Here, the dominant protrusion formed at $r=0$; the undulation pattern at the final time shows progressively wider and shallower peaks downstream. Depending on input variables however, the dominant protrusion in cases leading to \textsf{UTN} instability was also observed to develop off-axis. In all those cases however, the undulation pattern remained confined to a radial boundary $r < r_p + h_o$.

\begin{figure}[!htbp]
\centering
\includegraphics{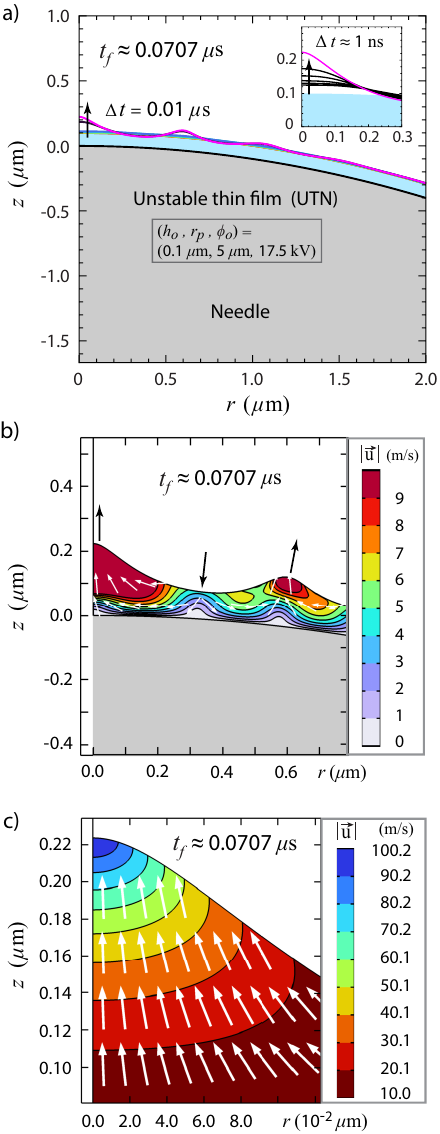}
\caption{(a) Protrusions in an unstable thin film (\textsf{UTN}) accelerating toward the field evaporation point (magenta curve) for $(h_o, r_p, \phi_o) = (0.1~\mu\textrm{m}, 5~\mu\textrm{m}, 17.5~\textrm{kV})$ at intervals $\Delta t$ of $0.01~\mu\textrm{s}$ (color) and $1.0$ ns (inset). Measured $E_o = 1.25 \textrm{GV/m}$. Dominant protrusion at $r=0$. (b) Flow speed and direction at $t_f$. (c) Magnified view near central axis.}
\label{fig:UTN}
\end{figure}

Comparison of the behavior of \textsf{UTN} systems generated with identical values $(h_o, r_p)$ but increasing $\phi_o$ \cite{TI26} reveals transitions in liquid pattern induced by a simple increase in $E_o$. For example, with input values $(h_o, r_p) = (0.1~\mu\textrm{m}, 5~\mu\textrm{m})$, while $\phi_o = 3~\textrm{kV}$ produced a draining film and $\phi_o = 5.0, 7.5, 10~\textrm{and}~12.5~\textrm{kV}$ produced an axial protrusion, the highest values $\phi_o =15, 17.5~\textrm{and}~20 ~\textrm{kV}$ led to linearly unstable films. The dominant protrusion was observed to accelerate along the central axis except for the highest value $\phi_o = 20 ~\textrm{kV}$ where it shifted off-axis to $r_f= 0.24~\mu\textrm{m}$.

To appreciate the relative influence of different forces acting on the liquid layer, one can inspect the magnitude of \textsf{Re} and \textsf{We} for fixed values $h_o$ and $r_p$ as $\phi_o$ is increased. For $(h_o, r_p) = (0.1~\mu\textrm{m}, 5~\mu\textrm{m})$, the increase from 3 kV to 20 kV only increases \textsf{Re} from 5 to 33; however, \textsf{We} increases from 555 to 24,700. These numbers reflect the fact that even though viscous shear stresses in a liquid layer in the submicron range are indeed very large and therefore contribute a strong retarding influence, the Maxwell stresses in the apical region dominate the process. Estimates of the viscous shear stress evaluated at the liquid apex and in the thin interstitial region between the first two protrusions confirm magnitudes several orders of magnitude smaller than the net pressure acting on the  liquid apex. In this example and similar others, it is not the ratio of inertial to viscous shear forces per unit volume which control the transition from $\textsf{ED} \rightarrow \textsf{A} \rightarrow \textsf{UTN}$ but rather the ratio of Maxwell to capillary stresses.

Figure \ref{fig:UTN}(b) shows the distribution in flow speed at $t_f$ in the vicinity of the first two  protrusions nearest the central axis. The magnified image in \ref{fig:UTN}(c) confirms the enormous increase in flow speed in the direction normal to the substrate. For the dominant protrusion at $r=0$, the liquid apex reaches a speed in excess of 100 m/s in roughly 70 nanoseconds, an extreme acceleration of the order of $10^9~\textrm{m}/\textrm{s}^2$. The only known systems prone to such extreme acceleration of which we are aware are charged particles undergoing centripetal acceleration in the Large Hadron Collider and the gravitational acceleration at the outer boundary of neutron stars.

\subsubsection{Unstable thick layer {(\textsf{UTK})}}
\label{subsec:UTK}
\vspace{-1em}
\begin{figure}[!htbp]
\centering
\includegraphics{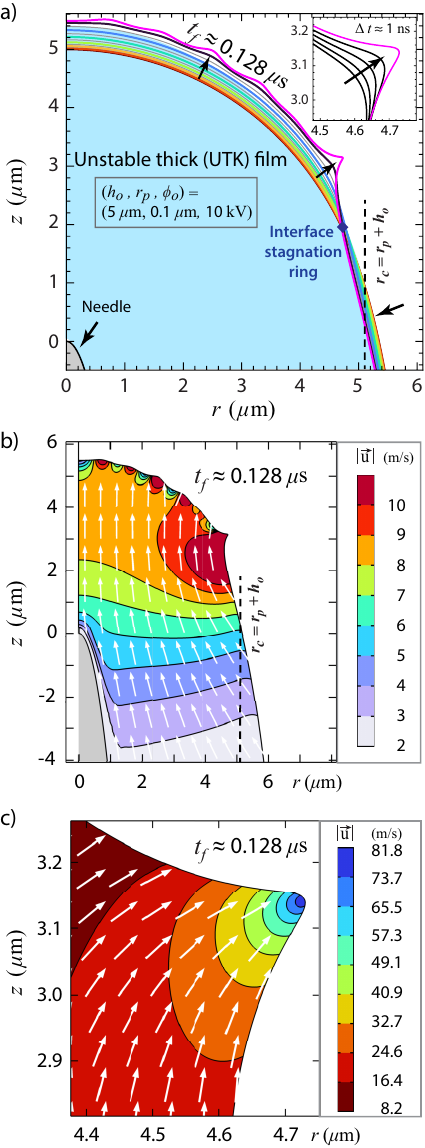}
\caption{(a) Protrusions in  unstable thick film (\textsf{UTK}) accelerating toward field evaporation point (magenta curve) for $(h_o, r_p, \phi_o) = (5~\mu\textrm{m}, 0.1~\mu\textrm{m}, 10~\textrm{kV})$ at intervals $\Delta t$ of $0.01~\mu\textrm{s}$ (grey), $0.02~\mu\textrm{s}$ (color) and $1.0$ ns (black). Measured $E_o = 0.97 \textrm{GV/m}$. Dominant protrusion downstream of interface stagnation ring. (b) Flow speed and direction at $t_f$. (c) Magnified view near dominant apex.}
\label{fig:UTK}
\end{figure}
The undulation pattern in Fig. \ref{fig:UTK} is an example of an unstable thick film \textsf{UTK}. Here as well, the curvature of the substrate causes spatial variation in the electric field distribution which leads to a variation in film thickness and therefore amplitude modulation in peak height. In contrast to the example in Fig. \ref{fig:UTN} where the amplitudes of the wave train diminish with increasing $r$, here they increase toward the most prominent peak. Closer to the central axis, the undulations become progressively wider and shallower which causes those protrusions to undergo slower acceleration by comparison. Depending on input parameters, the dominant protrusion in cases generating \textsf{UTK} was also observed to form off-axis. In all such cases however, the protrusion array remained confined within the boundary radius $r_p + h_o$.

The color map of the flow speed and direction in Fig. \ref{fig:UTK}(b) differs from that in Fig. \label{fig:UTN}(b) mostly because the liquid layer is thicker and the applied potential higher. Higher flow mobility leads to formation of the dominant protrusion off-axis, slightly downstream of the interface stagnation ring. The velocity field at $t_f$ reveals two distinct zones: (i) undulatory flow contours immediately beneath the \textsf{LV} interface which extends downstream of the  dominant protrusion to the central axis and (b) flow stratification without interface undulation upstream of the dominant protrusion. There also appears a submicron boundary layer immediately adjacent to the surface of the needle where the flow transitions from speeds of several m/s to less than a couple m/s.

Although examples of \textsf{UTK} represent a form of EHD instability in the thick film regime, in absolute terms the initial film thickness $h_o$ is still only a few microns or so. As the peaks of the wave train accelerate toward the extractor, the interstitial regions between neighboring protrusions become progressively thinner, essentially locking peak positions in place throughout the growth process since the field evaporation point is always reached so quickly. In Fig. \ref{fig:UTK}(a), there occurs only a very slight leftward shift in the location of the dominant protrusion.

We also mention here that whenever the dominant protrusion formed at the trailing edge of the undulation waveform, there never appeared any smaller peaks upstream of that location. Perhaps this is due to the proximity of the  interface stagnation zone, which may have dampened the energy required for additional distortion of the interface needed to generate additional undulations. The observed connection between the location of the dominant protrusion and the interface stagnation point requires further study. However as before, no matter where the relative location of the dominant protrusion within the undulation waveform, it was always the case that the entire waveform remained confined within a boundary radius $r_p + h_o$.

For \textsf{UTK} systems in which the dominant peak was upstream of all other peaks, the protrusion  always resembled the ridge-like shape of a coronal protrusion. Given that $h_o/r_p = 50$ for the system in Fig. \ref{fig:UTK}(a), it is likely that the negative contribution to the overall liquid flux induced by the  gradient in curvature at the tip led to an enhancement in film thickness near the coordinate $(r_f, z_f) = (4.73\,\mu\textrm{m}, 3.14\,\mu\textrm{m}$, resulting in faster acceleration there. Additional runs at fixed values of $h_o$ and $r_p$ but increasing $\phi_o$ resulted in the following pattern sequence:  \textsf{A} for $\phi_o = 2.5\,\textrm{kV}~\textrm{and}~3.0\,\textrm{kV}$, \textsf{C} for $\phi_o = 4.0\,\textrm{kV}, 5.0\,\textrm{kV}, 6.0\,\textrm{kV}~\textrm{and}~7.5\,\textrm{kV}$ and \textsf{UTK} for $\phi_o = 10\,\textrm{kV}, 12.5\,\textrm{kV}~\textrm{and}~ 15\,\textrm{kV}$. Additional such trends can be found in Ref. [\onlinecite{TI26}]. Runs conducted with $h_o/r_p \geq 1$ but relatively small values $\phi_o$ and $r_p$ (i.e. very sharp tips) tended to promote drainage, as expected.
\vspace{-1em}
\section{Power law regime prior to blowup regime}
\label{sec:tippowerlaw}
Several fundamental studies of EHD protrusion formation in simplified model systems have demonstrated the sudden sharp rise in the speed of the liquid apex with analogous increase in the Maxwell, capillary and kinetic pressures \cite{Z01,SZ04,BT11,AT19,ZT21}. The accelerated reduction in the apical curvature radius and self-amplification of the local field strength is a self-similar process which causes divergence of the physical variables in finite time. This process occurs in both inviscid \cite{ZT21} and viscous \cite{AT19} models of perfectly conducting fluids, the latter reference demonstrating that this singular behavior occurs in EHD systems with Reynolds numbers spanning more than five decades \cite{FN3}. Readers may enjoy the instructional review by Eggers and Fontelos \onlinecite{EF09}, which discusses the nature of finite time blowup solutions in hydrodynamic systems with moving boundaries. In our study, similar divergence in the apical speed, Maxwell pressure and capillary pressure was also observed. An in-depth investigation of this late stage regime for the \textsf{mLMIS} model will be forthcoming in a separate publication.

Here we demonstrate power law behavior extending from early to intermediate times (i.e. first stage) characterizing the motion of the liquid apex at $r=0$, which precedes onset of finite time blowup (i.e. second stage). For simplicity, we focus below on systems representing \textsf{A} and \textsf{ED} flow. Systems which developed other protrusion patterns, such as $\textsf{C}$, $\textsf{UTN}$ and $\textsf{UTK}$, were observed to undergo similar two-stage growth with similar exponents for the first stage.
\begin{figure}[!htbp]
\centering
\includegraphics{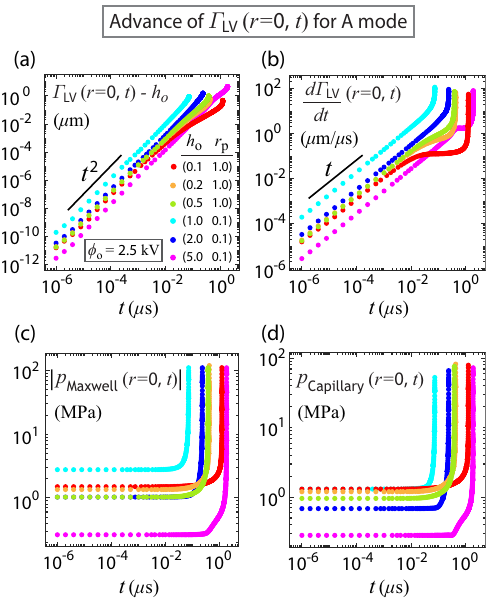}
\caption{Motion of \textsf{LV} interface along central axis for (\textsf{A}) configurations. (a) Displacement function $\Gamma_\textsf{LV}(r=0,t)-h_o \sim t^\beta$ with
$\beta \approx 2$. (b) Displacement speed $d\Gamma_\textsf{LV}(r=0,t)/dt \sim t^\gamma$ with $\gamma \approx 1$. (c) Maxwell pressure $|p_\textsf{Maxell}(r=0, t)|$. (d) Capillary pressure $p_\textsf{Capillary}(r=0, t)$. (Measured exponents from least squares fit over interval $[10^{-6}, 10^{-2}]~(\mu\textrm{s})$ are listed in  Ref. [\onlinecite{TI26}].)}
\label{fig:apexaxial}
\end{figure}

Shown in Fig. \ref{fig:apexaxial} are measurements of the interface displacement function  $\Gamma_\textsf{LV}(r=0,t)-h_o$, speed $d\Gamma_\textsf{LV}(r=0,t)/dt$, Maxwell pressure $|p_\textsf{Maxell}(r=0, t)|$ and capillary pressure $p_\textsf{Capillary}(r=0, t)$ for cases sprouting an axial protrusion. Motion during the first stage confirmed quadratic-like displacement and consequently, linear-like  increase in speed spanning more than four decades in time. Assuming $d\Gamma_\textsf{LV}(r=0,t)/dt \sim t^\gamma$, the measured exponents for the systems listed in Fig. \ref{fig:apexaxial}(a) ranged from
$0.93 \leq \gamma \leq 1.00$ covering the thin and thick regimes. During this first stage, there occurred only a small increase (on a log-log scale) in $|p_\textsf{Maxwell}(0,t)|$ and $|p_\textsf{Capillary}(0,t)|$ relative to the divergent behavior defining the second stage. Inspection of the liquid profiles $\Gamma_\textsf{LV}(r,t)$ affirmed, as expected, that the sudden up tick in speed and pressures reflects the initial emergence of a small local elevation in film thickness. Prior to such formation, the shape of the liquid coating the needle tip resembles an inflation of the original offset curve.

\begin{figure}[!htbp]
\centering
\includegraphics{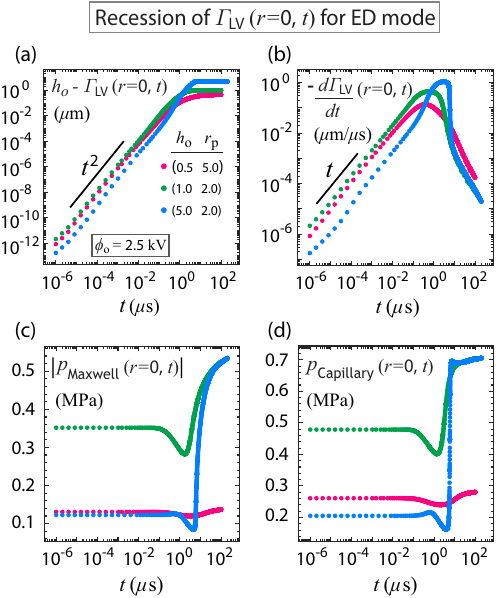}
\caption{Motion of \textsf{LV} interface along central axis for \textsf{ED} configurations. (a) Displacement function $h_o-\Gamma_\textsf{LV}(r=0,t) \sim t^\beta$ with $\beta \approx 2$. (b) Displacement speed $-d\Gamma_\textsf{LV}(r=0,t)/dt \sim t^\gamma$ with
$\gamma \approx 1$. (c) Maxwell pressure $|p_\textsf{Maxell}(r=0,t)|$. (d) Capillary pressure $p_\textsf{Capillary}(r=0,t)$. (Measured exponents from least squares fit over interval $[10^{-6}, 10^{-1}]~(\mu\textrm{s})$ are listed in Ref. [\onlinecite{TI26}].)}
\label{fig:apexED}
\end{figure}

Shown in Fig. \ref{fig:apexED} are measurements of the interface displacement function $h_o - \Gamma_\textsf{LV}(r=0,t)$, speed $-d\Gamma_\textsf{LV}(r=0,t)/dt$, Maxwell pressure $|p_\textsf{Maxell}(r=0, t)|$ and capillary pressure $p_\textsf{Capillary}(r=0, t)$ for cases experiencing electrified drainage. The behavior shown is similar to the examples in Fig. \ref{fig:apexaxial}. Assuming $-d\Gamma_\textsf{LV}(r=0,t)/dt \sim t^\gamma$, the measured exponents for the systems in Fig. \ref{fig:apexED} ranged from $0.99 \leq \gamma \leq to 1.04$. Here too,  there exists a distinct second stage of evolution, but it cannot be related to any protrusion formation since no such structures are possible in the examples of electrified drainage. In contrast to the blowup behavior in Fig. \ref{fig:apexaxial}, the results in Fig. \ref{fig:apexED}  highlight a second stage marked by a significant and progressive slowdown in the speed of the liquid interface as it approaches the surface of the needle. Such flow retardation is caused by a substantial increase in the shear viscous stress within an ultrathin film undergoing further thinning. The ultrathin film exhibits a significant increase in $|p_\textsf{Maxell}(r=0, t)|$ and $p_\textsf{Capillary}(r=0, t)$ because the curvature radius of the receding interface is approaching that of the needle tip $r_p$.

The power law exponents noted above can be intuited from a simple scaling analysis of Eq. (\ref{eq:NS}) applicable to both \textsf{A} and \textsf{ED} flow during the first stage of interface motion. During this stage, we assume that the  viscous shear stresses are far smaller than the prevailing normal stresses $p_\textsf{Maxwell}(0,t)$ and $p_\textsf{Capillary}(0,t)$, an assumption easily confirmed by estimates based on the film thickness and radial speed. Equation (\ref{eq:NS}) then simplifies accordingly:
\begin{equation}
\rho \left(\frac{\partial w}{\partial t} \!+\!
w \frac{\partial w}{\partial z}\right)\!=\!
-\frac{\partial}{\partial z} \left(p_\textsf{M} + p_\textsf{C}\right) ~~\textrm{at}~ z\!=\!\Gamma_\textsf{LV}(0,t)~,
\label{eq:reducedNS}
\end{equation}
$p_\textsf{M}$ and $p_\textsf{C}$ denote respectively the Maxwell and capillary pressures at the moving interface. During the first stage of evolution, the shape of the \textsf{LV} interface at the central axis, whether advancing or receding, resembles either an inflation or deflation of the original offset curve. As a result, the Maxwell and capillary stresses change ever so slowly during this period such that their time dependence can be ignored. The balance of terms in Eq. (\ref{eq:reducedNS}) therefore requires $w(0,t) \sim t$ and $w^2/z \sim w^2/\Gamma_\textsf{LV}(0,t)$, which yields the power law $\Gamma_\textsf{LV}(0,t) \sim t^\beta$ with $\beta = 2$. Least squares fits over the range $10^{-6} - 10^{-2}~\mu\textrm{s}$ in Fig. \ref{fig:apexaxial}(a) in the order of systems shown yielded $1.91\pm1.15 \times 10^{-2} \leq \beta \leq 1.97\pm8.91 \times 10^{-3}$. Least squares fits over the range
$10^{-6} -10^{-1}~\mu\textrm{s}$ in Fig.\\ref{fig:apexED}(a) in the order shown yielded $1.96\pm6.24 \times 10^{-3} \leq \beta \leq 2.00\pm1.22 \times 10^{-2}$.

\section{Mapping of liquid pattern to initial \textsf{Re} and \textsf{We}}
\label{sec:ReWeMap}
\begin{figure}[!htbp]
\centering
\includegraphics{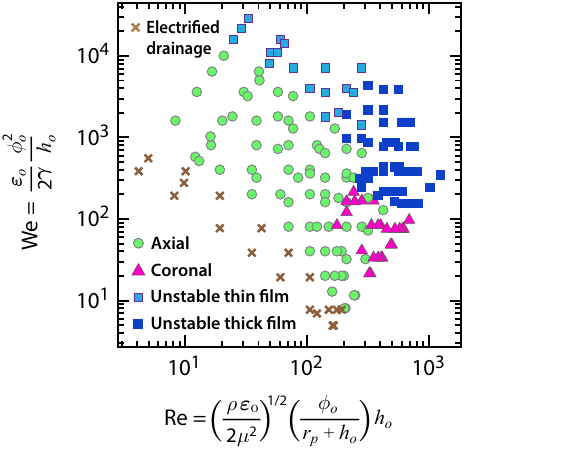}
\caption{Composite diagram for simulations linking liquid pattern to input values $(h_o, r_p, \phi_o)$, as quantified by the Reynolds and Weber number}.
\label{fig:ReWeplot}
\end{figure}

What is the connection between the input values $(h_o, r_p, \phi_o)$ and the type of liquid pattern generated? Such a question is only meaningful, of course, if the flow near the needle tip is not too dependent on larger scale features of the \textsf{mLMIS} system (e.g. overall shape of the needle, radius of the extractor aperture, etc.) and if the field evaporation point is reached so quickly such that the system maintains memory of the input values $(h_o, r_p, \phi_o)$. For the parameter range in this study, the field strengths acting on the liquid interface near the needle tip were so large as to cause strong localization of all type protrusions within the characteristic radius $r_p + h_o$, whose maximum for cases with $r_p = h_o = 5~\mu\textrm{m}$ was therefore $10~\mu\textrm{m}$. Once a protrusion formed, it essentially remained in place except for further apical sharpening. The mapping in Fig. \ref{fig:ReWeplot} reveals the correspondence between the input variables and the resulting liquid pattern as catalogued by the Reynolds number \textsf{We} and Weber number \textsf{Re}) of each system simulated.

Additional physical insight is obtained from inspection of the ratio
\begin{align}
\label{eq:WeReratio}
\frac{\textsf{We}}{\textsf{Re}} & = \sqrt{\frac{\varepsilon_o  \mu^2}{2 \rho \gamma^2}} ~ \frac{\phi_o}{r_p + h_o}~ \bigg(\frac{r_p + h_o}{h_o}\bigg)^2 \\
&= \sqrt{\frac{\varepsilon_o  \mu^2}{2 \rho \gamma^2}} ~ \frac{\phi_o}{\alpha~(r_p + h_o)} ~.
\label{eq:finalWeReratio}
\end{align}
The first term on the right of the equal sign is a pre-factor based exclusively on the material constants of the liquid propellant. The second term is the  characteristic field strength $E_c$ defined in Table \ref{tbl:scalings}, which also appears in the Lama and Gallo relation in Eq. (\ref{eq:LGshapefactor}). In Eq. (\ref{eq:WeReratio}), we see that $E_c$ is amplified by the ratio $\alpha$ defined earlier in Eq. (\ref{eq:alpharatio}). While $\alpha$ was introduced there to distinguish between the two types of EHD instability \textsf{UTN} and \textsf{UTK}, the ratio is equally helpful in differentiating between the thin and thick regimes of  \textsf{ED}, \textsf{A} and \textsf{C}. With this in mind,  the three terms in Eq. (\ref{eq:finalWeReratio}) reveal the influence of factors controlling the liquid pattern generated - namely, (i) material constants of the liquid metal, (ii) field strength at the initial liquid apex $E_c=\phi_o/(r_p + h_o)$ and (iii) field enhancement factor $\alpha^{-1}$.

The information in Fig. \ref{sec:ReWeMap} can therefore be used to best steer operation of a \textsf{mLMIS} toward development of an axial protrusion. As it is well centered about the central axis, this formation is expected to offer superior stability for subsequent ion emission. The composite diagram can also be used to estimate the smallest voltage $\phi_o$ needed to generate this configuration for fixed values $h_o$ and $r_p$, which can therefore be used to minimize power requirements.  Conversely, for a fixed value $\phi_o$, the information in Fig. \ref{sec:ReWeMap} suggests the appropriate range of $h_o$ and $r_p$ for generating an axial protrusion. Such information is helpful in then identifying which types of  fabrication and deposition techniques are capable of achieving the desired values of $h_o$ and $r_p$.

While measurements of $\phi_o$ and $r_p$ are rather straightforward, the main experimental challenge is  accurate estimation of the initial film thickness $h_o$. A survey of the literature has revealed that in studies of externally wetted \textsf{mLMIS}, estimates of the liquid metal thickness are never reported. Unfortunately, most optical techniques are unsuitable for measurements of this sort involving an opaque and very thin liquid film. Newer techniques such as coherence scanning interferometry offer a potential solution but only work well with solid metal films supported on a flat substrate, not a highly curved substrate like the tip of a sharp microemitter needle. Until a better method is introduced, perhaps a rough estimate of the average value $\langle h_o \rangle$ can be extracted from the ratio $M/(\rho_m S)$ where $M$ is the mass of the solid layer of propellant metal coating the needle, $\rho_m$ is the density of the solid metal layer and $S$ is the estimated surface area of the microneedle. The value $M$ can be obtained by subtraction of the mass of a bare needle from one coated by the solid propellant. Another estimate of $\langle h_o \rangle$ can perhaps be extracted from back-illuminated optical micrographs of the tip region comparing the profiles of a bare and coated tip.

\section{Summary}
\label{sec:finalremarks}
\vspace{-1em}
To our knowledge, this work represents the first numerical study of the EHD behavior of realistic \textsf{mLMIS} from onset of electrification to the field strength representing the field evaporation point of gallium. The material constants of the propellant liquid as well as the geometry and dimensions specified are based on actual \textsf{mLMIS} platforms undergoing field testing by various groups. The main algorithm is based on the ALE finite element method, a technique which allowed high resolution tracking of the \textsf{LV} interface over a wide range in time and length scales. This method allowed reliable measurements even in sensitive regions prone to extremely high interface curvature and acceleration.

The parameter range for this study generated five distinct liquid patterns: three stable flows describing evolution of a single axial or coronal protrusion as well as electrified drainage from too small an applied voltage, and two un stable configurations representing EHD instability with amplitude modulated peak heights in the so-called thin and thick regime. No matter which pattern emerged, all protrusions remained confined to an active zone with a maximum boundary radius given by the simple sum $r_p + h_o$. This characteristic radius also happens to define the initial curvature radius of the wetted tip, where here ranged from $0.2 - 1.0~\mu\textrm{m}$, dimensions far  smaller than the extractor aperture radius of $200 \mu\textrm{m}$. This strongly suggests that eventual ion emission from any of the off-axis protrusions observed, should remain well collimated and well within the radius of the aperture. If so, then even a dominant protrusion at the furthest from the central axis should not impinge on any extractor surface. Of course, this is true so long as any space charge effects which accompany ion emission are not so strong as to cause significant beam divergence.

From what is available in the literature, it appears that the selection of parameters $h_o$, $r_p$ and $\phi_o$ in \textrm{mLMIS} devices has relied exclusively on trial and error testing of LMIS utilizing macroscale capillary or externally wetted needles or else systems using ionic liquids, whose behavior substantially differs from that of liquid metals. The composite map in Fig. \ref{fig:ReWeplot} therefore offers a more informed guide for design and operation of \textsf{mLMIS}, which can be refined by incorporating additional features into the model. On a fundamental level, the ratio \textsf{We}/\textsf{Re} also reveals the three key variables controlling selection of liquid pattern - namely, the characteristic field strength $E_c=\phi_o/(r_p + h_o)$, aspect ratio $\alpha = [h_o/(r_p + h_o)]^2$, and a factor accounting for the material constants of the metal propellant. So long as gravitational forces are small or irrelevant, the same patterns should appear in externally wetted macroneedles. The mapping in Fig. \ref{fig:ReWeplot} supports the original hypothesis by Lama and Gallo \cite{LG74} that the overall shape of a needle, assuming it is long. slender and sharp with a tip to extractor distance several factors larger than the average needle radius, should not be all that important to LMIS behavior. The simulations confirm that the liquid pattern which develops is controlled by the three key ratios which establish the magnitude of \textsf{We} and \textsf{Re}.

We anticipate that the liquid patterns revealed in this study likely develop in other \textsf{mLMIS} systems so long as the liquid flux to the tip is not impeded by a feature not included in our model nor the constitutive equation for the liquid metal far different than a Newtonian fluid. If so, we anticipate similar behavior even in LMIS systems built around a needle of porous metal \cite{VS11}, so long as the thickness of the initial liquid metal film in the region of the needle tip is larger than the average amplitude of the surface roughness. The shape of the initial liquid interface in the active zone should then resemble the kind of smooth and rounded offset curves defining the initial liquid metal layers in this study. In summary, we hope these findings promote additional interest in advancing computational design of novel and efficient  \textsf{mLMIS} devices optimized for scalable thrust with minimal power requirements.
\begin{acknowledgments}
\vspace{-1em}
The authors gratefully acknowledge Dr. Peter Thompson for administering the {LIS2T} computing cluster and licensed software used in this study.
\end{acknowledgments}
\section{Author declaration}
\vspace{-1em}
The authors have no conflicts to disclose.
\section{Author contributions}
\vspace{-1em}
Conceptualization: S.M.T.; Methodology: S.M.T.; Software: S.M.T., C.I.; Investigation: S.M.T., C.I.; Formal analysis: S.M.T.; Visualization: S.M.T., C.I.; Validation: S.M.T., C.I.; Data curation: S.M.T., C.I.; Project administration: S.M.T.; Resources: S.M.T.; Writing original draft: S.M.T.; Writing review \& editing: S.M.T.
\section{Data availability statement}
Supporting data to be made openly available at time of publication when embargo period expires \cite{TI26}.
\clearpage

\begin{thebibliography}{74}
\bibitem [{FN1()}]{FN1}%
  \BibitemOpen
  \href@noop {} {}\bibinfo {note} {The Weber number is sometimes alled the
  capillary number \cite{AT19}.}\BibitemShut {Stop}%
\bibitem [{FN3()}]{FN3}%
  \BibitemOpen
  \href@noop {} {}\bibinfo {note} {Reynolds number in this work is defined
  differently than in Ref. [\onlinecite{AT19}].}\BibitemShut {Stop}%
\end{thebibliography}
%

\end{document}